\documentclass{article}
\usepackage[margin=0.8in,a4paper]{geometry}

\usepackage{amsmath,amsthm,amssymb}
\usepackage{enumerate}
\usepackage{color}
\usepackage{xcolor}
\usepackage{url}
\usepackage{balance}
\usepackage{graphicx} 
\usepackage{mathrsfs}
\usepackage{epsfig}
\usepackage{verbatim}
\usepackage{bbm}

\usepackage{multicol}
\usepackage{lipsum}
\usepackage{etoolbox}
\usepackage{algpseudocode}
\usepackage{algorithm}
\usepackage{amsmath, amsfonts, amssymb}

\usepackage{pgfplots}
  \pgfplotsset{compat=newest}
  \usetikzlibrary{plotmarks}
  \usetikzlibrary{arrows.meta}
  \usepgfplotslibrary{patchplots}
  \usepackage{grffile}
  \usepackage{amsmath}

\usepackage{tikz}
\usetikzlibrary{shapes.geometric, arrows.meta, positioning, calc}

\newcommand*{\rom}[1]{\expandafter\@slowromancap\romannumeral #1@}

\newcommand{\bbP}{\mathbb{P}}
\newcommand{\bbR}{\mathbb{R}}

\newcommand{\calD}{\mathcal{D}}

\newcommand{\calH}{\mathcal{H}}

\newcommand{\calS}{\mathcal{S}}

\newcommand{\calX}{\mathcal{X}}
\newcommand{\calY}{\mathcal{Y}}
\newcommand{\calZ}{\mathcal{Z}}

\newcommand{\hatcalH}{\hat{\calH}}

\newcommand{\removed}[1]{}


\usepackage{dsfont}
\usepackage[OT1]{fontenc}

\newcommand{\mc}[1]{\mathcal{#1}}
\newcommand{\eps}{\varepsilon}

\newcommand{\R}{\mathbb{R}}

\newcommand{\br}[1]{\left(#1\right)}
\newcommand{\sbr}[1]{\left[#1\right]}
\newcommand{\cbr}[1]{\left\{#1\right\}}
\newcommand{\abs}[1]{\left|#1\right|}
\newcommand{\norm}[1]{\abs{\abs{#1}}}

\DeclareMathOperator*{\di}{\mathrm{d}\!}

\newcommand{\boldeps}{\boldsymbol{\eps}}
\newcommand{\bolddelta}{\boldsymbol{\delta}}

\newcommand{\regtradeoff}[1]{\mathcal{\uppercase{#1}}}
\newcommand{\regtradeoffindex}[2]{\regtradeoff{#1}_{#2}}

\newcommand{\regsym}{\mc{R}}
\newcommand{\reg}[1]{\regsym\br{#1}}
\newcommand{\regdp}[2]{\regsym\br{#1,#2}}
\newcommand{\regcomposedp}[3]{\regsym_{#3}\br{#1,#2}}

\newcommand{\regheterdpgen}[1]{\mc{C}\br{#1}}
\newcommand{\regheterdp}[3]{\mc{C}_{#3}\br{#1,#2}}
\newcommand{\regheterdpsingleparam}[2]{\mc{C}_{#2}\br{#1}}

\newcommand{\subsample}[2]{C_{#1}\br{#2}}

\usepackage{mathtools, stmaryrd}
\usepackage{xparse} 
\DeclarePairedDelimiterX{\Iintv}[1]{\llbracket}{\rrbracket}{\iintvargs{#1}}
\NewDocumentCommand{\iintvargs}{>{\SplitArgument{1}{,}}m}
{\iintvargsaux#1} %
\NewDocumentCommand{\iintvargsaux}{mm} {#1\mkern1.5mu,\mkern1.5mu#2}

\graphicspath{{assets/}}

\theoremstyle{thmstyleone}%
\newtheorem{theorem}{Theorem}
\newtheorem{proposition}{Proposition}%
\newtheorem{lemma}{Lemma}
\newtheorem{corollary}{Corollary}
\theoremstyle{thmstyletwo}%
\newtheorem{remark}{Remark}%
\newtheorem{assumption}{Assumption}%
\theoremstyle{thmstylethree}%
\newtheorem{definition}{Definition}

\newcommand{\brext}[1]{\ifdef{\extended}{#1}{(#1)}}
\usepackage[fontsize=12pt]{fontsize}
\usepackage[sort&compress,numbers]{natbib}

\title{Hypothesis Testing Methods for Differential Privacy Compositions}
\author{Cemre Cadir*, Salim Najib*, Yanina Y. Shkel*}
\date{\today}

\newcommand*{\extended}{}
\let\svthefootnote\thefootnote

\begin{document}

\maketitle

\let\thefootnote\relax\footnote{* EPFL (École Polytechnique Fédérale de Lausanne), Switzerland. Alphabetical author ordering.}
\addtocounter{footnote}{-1}\let\thefootnote\svthefootnote

\abstract{The exact composition of mechanisms for which multiple differential privacy (DP) constraints hold simultaneously is studied. The resulting privacy region admits an exact representation as a mixture over compositions of mechanisms of heterogeneous DP guarantees. This result is shown through a structural lemma for mixtures of binary hypothesis tests. Then, the developed methodology is applied to approximate $f$-DP composition, and lastly to concrete problems in privacy: timing attack protection and the analysis of noisy stochastic gradient descent.}

\section{Introduction}\label{sec:introduction}
In this work, we present new composition theorems for differentially private (DP) mechanisms \brext{\cite{dwork2006calibrating,dwork2006our}} and apply them to approximate the composition of  $f$-differentially private ($f$-DP) mechanisms~\brext{\cite{fdp}}. Our work leverages the hypothesis testing perspective that has been shown to be especially useful to prove composition theorems for privacy preserving mechanisms \brext{\cite{wasserman2010statistical,compositiontheorem,dptv}}. 

\subsection{Differential Privacy and $f$-DP}
Differential privacy~\brext{\cite{dwork2006calibrating,dwork2006our}} is a widely studied worst-case privacy measure\ifdef{\extended}{~\cite{dwork2008differential,wasserman2010statistical,duchi2013local,kairouz2014extremal,bassily2015local,murtagh2015complexity,abadi2016deep,bun2016concentrated,compositiontheorem,mironov2017renyi,koskela2020computing,asoodeh2020better,liu2021machine,gopi2021numerical,koskela2021computing,zhu2022optimal,fdp,ldpsurvey,dptv,guerra2024composition,compfdp}}{}. It provides strong guarantees that limit the ability to distinguish between two neighbouring databases: that is, two databases that differ in a single record.
\begin{definition}[Differential Privacy,~\cite{dwork2006calibrating,dwork2006our}] \label{def:dp}
A mechanism $M : \calD \to \calY$ is $(\eps, \delta)$-differentially private (or $(\eps, \delta)$-DP), if for all pairs of neighbouring databases $D_0, D_1 \in \calD$ and any subset $\calS \subseteq \calY$, we have
\begin{align}
\bbP[M(D_0) \in \calS] \leq e^\eps \bbP[M(D_1) \in \calS] + \delta \label{eq:dp_def}.
\end{align}
The special case with $\delta = 0$ is called pure $\eps$-DP.
\end{definition}
Differential privacy is typically implemented by the addition of appropriately scaled noise to non-private queries.
\begin{definition}[Gaussian and Laplace mechanisms] \label{def:mechanisms}
Let $g: \calD \to \calY$ be a non-necessarily private query, and define the additive noise mechanism\begin{equation}
    M(D) = g(D) + Z.
\end{equation}
If $Z$ is Laplace-distributed, then $M$ is called a Laplace mechanism. Likewise, if $Z$ follows a Gaussian distribution, then $M$ is a Gaussian mechanism.
\end{definition}
With proper noise scaling with respect to the sensitivity properties of $g$, a Laplace mechanism can be $\eps$-DP and a Gaussian mechanism can be $(\eps,\delta)$-DP with $\delta > 0$ \brext{\cite{dwork2006calibrating}}. We will see later that multiple $(\eps,\delta)$ pairs hold for the same mechanism $M$.

Definition~\ref{def:dp} could alternatively be formulated as a constraint on the trade-off function of the hypothesis test employed by the adversary \brext{\cite{wasserman2010statistical,compositiontheorem}}. Motivated by this, \cite{fdp} introduced $f$-DP. In $f$-DP, trade-off functions $f$ have infinite degrees of freedom and can precisely describe the privacy of a mechanism, such as those given in Definition~\ref{def:mechanisms}. This is in contrast to $(\eps,\delta)$-DP where the privacy level is expressed with two parameters. An interesting feature of the $f$-DP framework is the equivalence of a symmetric trade-off function $f$ and a (potentially infinite) collection of $(\eps,\delta)$-DP guarantees. This equivalence suggests that an $f$-DP guarantee can be approximated by multiple DP constraints and motivates the study of such settings in this paper. Using multiple DP constraints, we can approach an arbitrary $f$-DP constraint and approximate its $k$-fold composition.

\subsection{Composition Theorems}

In most differentially private applications, the same database is reused for multiple queries as opposed to just a single query. 
Privacy degrades with such repeated querying, and it is crucial to quantify the loss closely. The composition theorems characterise this privacy loss and facilitate a more favourable utility-privacy trade off under a fixed privacy budget. 
\ifdef{\extended}{
In~\cite{dwork2006our}, an initial bound is provided on $k$ compositions of $(\eps,\delta)$-DP and is shown to be $(k\eps,k\delta)$-DP. Since then, there has been a large body of work on composition theorems for differential privacy\ifdef{\extended}{~\cite{connectthedots,dwork2006our,dwork2006calibrating,dwork2008differential,murtagh2015complexity,abadi2016deep,bun2016concentrated,compositiontheorem,fdp,koskela2020computing,asoodeh2020better,gopi2021numerical,koskela2021computing,zhu2022optimal,dptv,guerra2024composition, compfdp}}{}. Some recent works have taken advantage of the hypothesis testing point of view of DP~\brext{\cite{wasserman2010statistical, compositiontheorem,murtagh2015complexity,dptv}}. \cite{compositiontheorem} compute the exact $k$-fold composition region for a single $(\eps,\delta)$-DP constraint in the adaptive setting is computed in~\cite{compositiontheorem}. This result is extended in~\cite{dptv} by taking total variation privacy into account, which is equivalent to having simultaneous $(\eps,\delta)$-DP and $(0,\eta)$-DP constraints on all $k$ mechanisms. The approach in~\cite{dptv} achieves tighter composition results compared to~\cite{compositiontheorem} whenever the mechanisms attain a non-trivial total variation constraint.  A tight heterogeneous composition theorem is proven in~\cite{murtagh2015complexity} in a similar manner.  A different approach is taken in~\cite{fdp}, which shows a central-limit like composition result for sufficiently smooth trade-off functions, yielding an approximation method for composition. 
}
{
\cite{dwork2006our} provide an initial bound on $k$ compositions of $(\eps,\delta)$-DP and show that it is $(k\eps,k\delta)$-DP. Since then, there has been a large body of work on composition theorems for differential privacy\ifdef{\extended}{~\cite{dwork2006our,dwork2006calibrating,dwork2008differential,murtagh2015complexity,abadi2016deep,bun2016concentrated,compositiontheorem,fdp,koskela2020computing,asoodeh2020better,gopi2021numerical,koskela2021computing,zhu2022optimal,dptv,guerra2024composition, compfdp}}{}. Some recent works have taken advantage of the hypothesis testing point of view of DP~\brext{\cite{wasserman2010statistical, compositiontheorem,murtagh2015complexity,dptv}}. \cite{compositiontheorem} compute the exact $k$-fold composition region for a single $(\eps,\delta)$-DP constraint in the adaptive setting. \cite{dptv} extend this result by taking total variation privacy into account. This is equivalent to having simultaneous $(\eps,\delta)$-DP and $(0,\eta)$-DP constraints on all $k$ mechanisms. This approach achieves tighter composition results compared to \cite{compositiontheorem} whenever the mechanisms attain a non-trivial total variation constraint. \cite{murtagh2015complexity} prove a tight heterogeneous composition theorem in a similar manner. \cite{fdp} take a different approach and show a central-limit like composition result for sufficiently smooth trade-off functions, yielding an approximation method for composition. 
}
Lastly, numerical FFT based methods~\brext{\cite{koskela2020computing,koskela2021computing,gopi2021numerical}} can achieve arbitrarily tight bounds for $f$-DP compositions, however they are more difficult to use as they typically require parameter fine-tuning.

\subsection{Our Contributions}
In this work we characterise DP compositions in several settings. Our main contribution is a composition theorem for $n$-DP mechanisms, which satisfy all $(\eps_i,\delta_i)$-DP constraints for $i \in \Iintv{1,n}$ simultaneously. Theorem~\ref{thm:main_gen} establishes the exact composition region in this setting, revealing the intimate relationship between the composition of $n$-DP constrained mechanisms and the heterogeneous composition. This relationship is a consequence of a basic lemma on the mixture of hypothesis tests and the hypothesis testing view of DP (Lemma~\ref{lem:mixture}). Thus, we find the exact heterogeneous composition of $x$ $\eps_1$-DP mechanisms and $y$ $\eps_2$-DP mechanisms in Theorem~\ref{thm:hetertwo}, and derive a more general result on heterogeneous composition in Lemma~\ref{lemma:heter_approx_dp_comp}. 
We also develop a method to approximate $f$-DP composition via $n$-DP constraint composition, motivated by~\cite{fdp}. These contributions extend the earlier version of this work~\brext{\cite{doubledp}}, generalising the findings in the $n=2$ case to general $n$-DP composition and $f$-DP approximation. Lastly, we apply our findings to timing attacks and stochastic gradient descent.

The remainder of this paper is structured as follows. In Section~\ref{sec:prelim}, we recall the hypothesis testing perspective on differential privacy and study mixtures of hypothesis tests. In Section~\ref{sec:main:results}, we present our results on heterogeneous composition. In Section~\ref{sec:multiDP}, we combine the previous sections together to compute the $n$-DP constraint composition region. In Section~\ref{sec:fdp}, we give an approximation method for $f$-DP composition and illustrate it with examples. In Section~\ref {sec:applications}, we show two possible applications of this work. Section~\ref{sec:conclusion} concludes the paper.

\section{Preliminaries}\label{sec:prelim}
\subsection{Hypothesis Testing and $f$-DP}
Binary hypothesis testing provides a very interesting point of view to understand and study DP. First, recall the binary hypothesis testing problem $\calH(P_0,P_1)$. Given probability distributions $P_0$ and $P_1$ on the same space:
\begin{align}
    \calH_0 &: Y \sim P_0  \nonumber \\
    \calH_1 &: Y \sim P_1. \nonumber
\end{align}
The goal is to design a \textit{measurable} and \textit{possibly non-deterministic} decision rule $\hatcalH : \calY \to \{ 0, 1 \}$. For a given $\hatcalH$, we define two errors:
\begin{align}
      \beta_\mathrm{I} := \beta_\mathrm{I}(\hat\calH) &= \bbP [ \hatcalH = 1 | \calH = 0 ] \label{eq:typeI} \mbox{ and} \\
      \beta_\mathrm{II} := \beta_\mathrm{II}(\hat\calH) &= \bbP [ \hatcalH= 0 | \calH = 1 ], \label{eq:typeII} 
\end{align}
where (\ref{eq:typeI}) is type I error or the probability of false alarm, and (\ref{eq:typeII}) is type II error or the probability of missed detection. In the conventional hypothesis testing problem, the goal is minimising these errors. However, from the perspective of privacy, we would like the adversary to have high errors when performing certain hypothesis tests. 

Given a hypothesis test $\calH(P_0,P_1)$, we define the trade-off function $f(P_0, P_1) : [0,1] \to [0,1]$ as
\begin{equation*}
f(P_0,P_1)(t) = \inf_{\hat\calH} \cbr{\beta_\mathrm{II} | \beta_\mathrm{I} \leq t}. 
\end{equation*}
We can interpret DP from the point of view of hypothesis testing~\brext{\cite{wasserman2010statistical,compositiontheorem}}. Define the trade-off function 
\begin{equation}
    f_{\eps,\delta}(t) = \max \cbr{0, 1 - \delta - e^{\eps}t, e^{-\eps}( 1 - \delta - t)}, \ t \in [0,1].
\end{equation}
An $(\eps,\delta)$-DP mechanism $M$ satisfies, for all neighbouring datasets $D_0, D_1 \in \calD$, with $M(D_i) \sim P_{M(D_i)}$,
\begin{equation}
    f\br{P_{M(D_0)},P_{M(D_1)}} \geq f_{\eps,\delta} \label{eq:f_eps,delta}.
\end{equation}

This interpretation inspired a very general variant of DP, called $f$-DP~\brext{\cite{fdp}}. Informally, a mechanism $M$ satisfies $f = f(P,Q)$-DP if differentiating two neighbouring databases $D_0$ and $D_1$ through $M(D_0)$ and $M(D_1)$ is at least as difficult as distinguishing $P$ and $Q$, for all false positive rate thresholds.
\begin{definition}[$f$-DP]
A mechanism $M$ satisfies $f$-DP if, for all neighbouring datasets $D_0, D_1 \in \calD$, 
\begin{equation}
    f\br{P_{M(D_0)},P_{M(D_1)}}(t) \geq f(t) \ \forall t \in [0,1].
\end{equation}
\end{definition}

Equation~\eqref{eq:f_eps,delta} indicates that $f$-DP reduces to $(\eps,\delta)$-DP with the appropriate trade-off function, i.e. $f = f_{\eps,\delta}$. Likewise, multiple $(\eps_i,\delta_i)$-DP constraints could also be reflected in the $f$-DP framework: let $\boldeps = (\eps_1, \ldots, \eps_n) \in (\R_+)^n$, $\bolddelta = (\delta_1, \ldots, \delta_n) \in [0,1]^n$, and 
\begin{equation}
    f_{\boldeps,\bolddelta}(t) = \max_{(\eps, \delta) \in (\boldeps,\bolddelta)} f_{\eps,\delta}(t) \ \forall t \in [0,1].
\end{equation}

\subsection{Privacy Regions}

Privacy regions offer an alternative way to express trade-off functions. They include all achievable error pairs below (and including) the random guessing line, that is, the line $\beta_\mathrm{I} + \beta_\mathrm{II} = 1$.
\begin{definition}[Privacy region of a trade-off function]
Let $f = f(P_0,P_1)$ be a trade-off function for a hypothesis test $\calH(P_0,P_1)$. The corresponding privacy region $\regtradeoff{f} \subseteq [0,1]^2$ is defined as the set of achievable $(\beta_\mathrm{I}, \beta_\mathrm{II})$ error pairs, as follows:
\begin{equation*}
    \regtradeoff{f} = \cbr{\begin{bmatrix}
        \beta_\mathrm{I} \\ \beta_\mathrm{II}
    \end{bmatrix} \in [0,1]^2 \ | \ 1 - \beta_\mathrm{I} \geq  \beta_\mathrm{II} \geq f(\beta_\mathrm{I})}. 
\end{equation*}
\end{definition}

In our work, we state our results as bounds on privacy regions. As in~\cite{compositiontheorem}, we write the privacy region associated with $f_{\eps,\delta}$ as $\regdp{\eps}{\delta}$.

We denote the privacy region of the intersection of the $n$ $(\eps_i,\delta_i)$-DP guarantees by 
\begin{equation}
    \regdp{\boldeps}{\bolddelta} = \bigcap_{i=1}^n \regdp{\eps_i}{\delta_i}.
\end{equation}
In other words, this intersection region signifies the privacy region of a mechanism with trade-off function $f_{\boldeps, \bolddelta}$.

In general, the trade-off function of an $(\eps, \delta)$-DP mechanism might not be equal to $f_{\eps,\delta}$. Hence, we define the notion of the privacy region of a mechanism. 
\begin{definition}[Privacy region of a mechanism, adapted from~\cite{compositiontheorem}]Let $D_0,D_1$ be neighbouring datasets. Then the privacy region of a mechanism $M$ with respect to the neighbouring pair $D_0,D_1$ is the convex hull of all achievable pairs of error-rates below (and including) the $\beta_\mathrm{I}(\hatcalH) + \beta_\mathrm{II}(\hatcalH) = 1$ line,\begin{equation}
\reg{M,D_0,D_1} = \mathrm{convex}\text{-}\mathrm{hull}\cbr{\br{\beta_\mathrm{I}(\hatcalH), \beta_\mathrm{II}(\hatcalH)} \ \biggm| \ \hatcalH \text{ s.t. } 1-\beta_\mathrm{I}(\hatcalH) \geq \beta_\mathrm{II}(\hatcalH)},
\end{equation}

where each $\hatcalH$ is a decision rule for $\calH\br{P_{M(D_0)}, P_{M(D_1)}}$. The privacy region of a mechanism $M$ is the union of all such regions defined over neighbouring pairs,
\begin{equation}
\reg{M} = \bigcup_{\substack{D_0, D_1\\ \text{neighbouring}}} \reg{M,D_0,D_1}.
\end{equation}
\end{definition}

This perspective on the privacy of a mechanism yields a geometric way of understanding its privacy guarantees, in terms of region inclusion. As~\cite{compositiontheorem} propose,
\begin{equation}
 M \text{ is } f\text{-DP} \iff \reg{M} \subseteq \regtradeoff{f}.
\end{equation}

\subsection{Adaptive Composition}
In the following, we will be concerned by the loss of privacy incurred by the application of multiple mechanisms on the same dataset, sequentially and possibly adaptively.
\begin{definition}[Adaptive composition]\label{def:adaptive_composition}
Let $M_1, \ldots, M_k$ be mechanisms, such that $M_1: \calD \to \calY_1$, $M_2: \calD \times \calY_1 \to \calY_2$, $\ldots$, $M_k: \calD \times \calY_1 \times \cdots \times \calY_{k-1} \to \calY_k$. The adaptive composition $M$ of $(M_1, \ldots, M_k)$, denoted $M = M_1 \circ \cdots \circ M_k$, is 
\begin{align}
    M: \calD &\to \calY_1 \times \cdots \times \calY_k\nonumber\\
    D&\mapsto M(D) = (M_1(D), M_2(D, M_1(D)), \ldots, M_k(D, M^{k-1}(D)))
\end{align}
where, for $j > 1$, $M^{j}(D) = (M_j(D, M^{j-1}(D)), M^{j-1}(D))$, and $M^1(D) = M_1(D)$.
\end{definition}
Non-adaptive composition or concatenation can be seen as a particular case of adaptive composition.
\begin{definition}[Non-adaptive concatenation]
With the same notation as Definition~\ref{def:adaptive_composition}, we say $M$ is the non-adaptive composition of $(M_1, \ldots, M_k)$ when each output $M_i(D, M^{i-1}(D))$ is independent from its history, $M^{i-1}(D)$. In this case, we write $M=M_1 \times \cdots \times M_k$.
\end{definition}

In the sequel, we will often study the adaptive composition of $k$ mechanisms that meet the same privacy constraints, which we will designate by their $k$-composition.
In particular, we are interested in the $k$-composition of $(\eps_i,\delta_i)$-DP mechanisms.

\begin{definition}[Composition region for multiple DP constraints]\label{def:mult_dp_comp}
With the same notation as above, we define the privacy region for the $k$-composition of $(\eps_i,\delta_i)$-DP mechanisms for $i\in\Iintv{1,n}:= [1,n] \cap \mathbb Z$ and $k \in \mathbb{N}^* := \mathbb{Z}_{\geq 1}$ to be $\regcomposedp{\boldeps}{\bolddelta}{k}$. 
\end{definition}

We also study heterogeneous composition, where the privacy guarantees of the mechanisms are not all identical.

\begin{definition}[Heterogeneous composition region] \label{def:het_comp}Let $\boldsymbol{x} = (x_i)_{i=1}^k \in \mathbb{N}^k$. The composition of $n = \sum_{i=1}^k x_i$ mechanisms such that $x_i$ of the mechanisms are $(\eps_i,\delta_i)$-DP is referred to as a heterogeneous composition, with privacy region $\regheterdpsingleparam{\boldeps,\bolddelta}{\boldsymbol{x}}$. When $\boldsymbol{x}$ is omitted and we write $\regheterdpgen{\boldeps, \bolddelta}$, then $\boldsymbol{x}$ is the all-1s vector.
\end{definition}    

A key observation about mechanisms' regions, proven in~\cite{compositiontheorem}, is the following data-processing inequality. Informally, we will say that a mechanism $M^*$ dominates $M$ when $M$ can be simulated through $M^*$.
\begin{definition}[Binary hypothesis domination]Let $D_0,D_1$ be neighbouring datasets. A mechanism $M$ is dominated by a mechanism $M^*$ on $\cbr{D_0,D_1}$ when, for any random variable $D$ supported on $\cbr{D_0,D_1}$, $M(D) - M^*(D) - D$ form a Markov chain. $M$ is dominated by a mechanism $M^*$ with respect to binary hypotheses when the above holds for all neighbouring pairs $(D_0,D_1) \in \calD^2$.
\end{definition}

The following remark is proven in~\cite{compositiontheorem} (Theorem 2.4).
\begin{remark}\label{remark:dominates_region}
Let $M$ and $M^*$ be two mechanisms.
If $M$ is dominated by $M^*$, then
\begin{equation}
    \reg{M} \subseteq \reg{M^*}.
\end{equation}
\end{remark}
This result generalises to the case where multiple $M_i$ are dominated by $M_i^*$.


\begin{lemma} \label{lem:domination}
Let $M_1, \ldots, M_k$, $M_1^*, \ldots, M_k^*$ be mechanisms, such that $M_i^*$ dominates $M_i$ for all $i \in \Iintv{1,k}$. Additionally assume the $M_i^*$ are independent of their history $M^{*,i-1}(D)$.
Then, 
\begin{equation}
    \reg{M_1 \circ \cdots \circ M_k} \subseteq \reg{M_1^* \times \cdots \times M_k^*}.
\end{equation}
\end{lemma}
This follows by first applying Theorem 10 from \cite{zhu2022optimal}. The conclusion follows by applying Remark~\ref{remark:dominates_region}. Lastly, we discuss a particularly interesting condition for domination, which is a partial converse to Remark~\ref{remark:dominates_region}. 
\begin{remark}\label{rem:partial_converse}
Let $D_0,D_1$ be neighbouring datasets, and $M, M^*$ be mechanisms such that $\reg{M,D_0,D_1} \subseteq \reg{M^*,D_0,D_1}$. Then $M^*$ dominates $M$ on $\cbr{D_0,D_1}$. If this holds for all neighbouring $D_0,D_1$, then $M^*$ dominates $M$ with respect to binary hypotheses.
\end{remark}
Remark~\ref{rem:partial_converse} follows from Theorem 10 of~\cite{blackwell}.

\subsection{Mixture of Hypothesis Tests}\label{sec:mixture}
In this section, we prove a new lemma on the mixture of hypothesis tests~\brext{\cite{torgersen1977mixture,lecam1986asymptotic}}. This lemma is at the core of our results, linking multiple DP constraint composition and heterogeneous composition. A similar yet distinct result is proven by \cite{polyanskiy2013saddlepoint}. Let $n \in \mathbb{N}^*$ and $(P^i,Q^i)$ be pairs of distributions on $\mathcal{Y}$, for $i \in \Iintv{1,n}$. We denote the associated hypothesis tests by $\calH^i = \calH(P^i, Q^i)$. The mixture distributions are defined as \[
P(y,i) = \alpha_i P_{Y|I}(y|i) = \alpha_i P^i(y), \ Q(y,i) = \alpha_i Q^i(y)
\]
where $\boldsymbol{\alpha} = (\alpha_i)_{i=1}^n \in [0,1]^n$ are fixed and satisfy $\sum_{i=1}^n \alpha_i = 1$. Then, the observed-class mixture hypothesis test is $\calH_m = \calH(P, Q)$, where the test $\calH^i$ is selected with probability $\alpha_i$. Note that, once randomly selected, $i$ is known to the observer.


\begin{lemma}[Trade-off function of a mixture of hypothesis tests]
\label{lem:mixture}
Let $f_i = f(P^i,Q^i)$ be the trade-off function for $\calH^i$. The trade-off function $f_m = f(P,Q)$ of $\calH_m$ satisfies
\begin{equation}\label{equ:mixture}
    f_m(t) = \min_{\substack{t_i \in [0,1], \ i \in \Iintv{1,n}\\ \sum_{i=1}^n \alpha_i t_i = t}} \sum_{i=1}^n \alpha_i f_i(t_i).
\end{equation}
\end{lemma}
To prove this lemma, consider that $f_m(t) = \inf_{\hat\calH_m}\cbr{\beta_\mathrm{II}^m|\beta_\mathrm{I}^m\leq t}$. For $\nu \in \cbr{\mathrm{I},\mathrm{II}}$, $\beta_\nu(\hat\calH_m) = \sum_{i=1}^n \alpha_i\beta_\nu^i(\hat\calH_m(\cdot,i)) := \sum_{i=1}^n \alpha_i\beta_\nu^i(\hat\calH^i)$ by routine arguments. The reformulated constraint becomes $\beta_\mathrm{I}^m = \sum_{i=1}^n \alpha_i t_i \leq t$, $t_i = \beta_\mathrm{I}^i(\hat\calH^i)$. Then, observe that $f_i(t_i) = f_i(\beta_\mathrm{I}^i(\hat\calH^i)) \leq \beta_\mathrm{II}^i(\hat\calH^i)$, leading to the rewriting of $\beta_\mathrm{II}^m$ as $\sum_{i=1}^n \alpha_i f_i(t_i)$. The precise arguments can be found in \ifdefined\extended
Appendix~\ref{subsec:mixture_lemma_proof}.
\else
   the supplementary material.
\fi
\begin{figure}[tb]
    \centering
\resizebox{.5\linewidth}{!}{\input{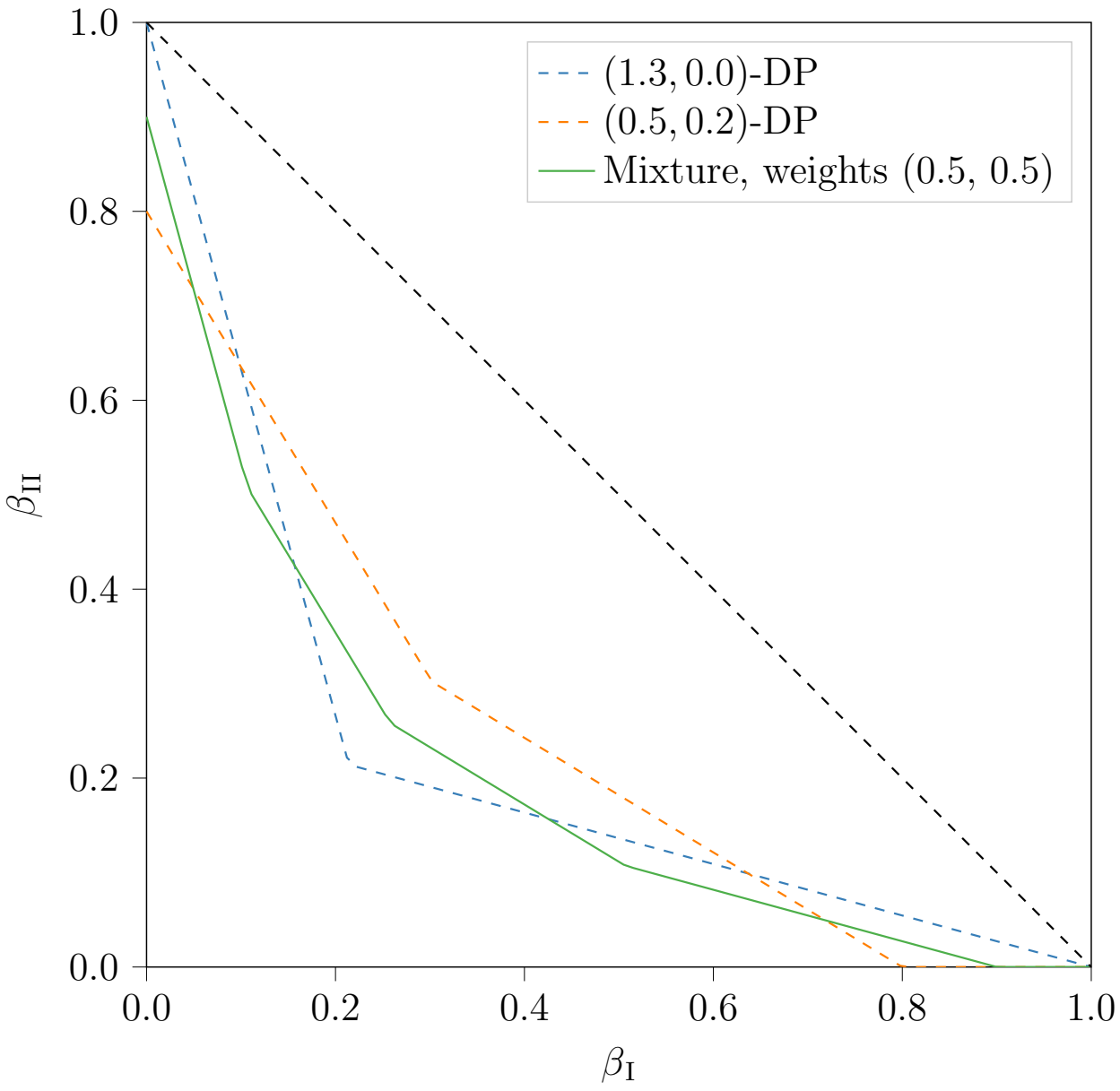}}
    \caption{The trade-off functions $f_{1.3,0}$ and $f_{0.5,0.2}$, and their mixture with weights $\alpha_i = 0.5$. The mixture region does not necessarily include the union of the original regions. Likewise, it is not necessarily included in the union of the original regions.} 
    \ifdef{\extended}{}{Alt text: Line graph comparing the trade-off functions for two differential privacy constraints and their equally weighted mixture region plotted against type one and type two error rates.}
    \label{fig:mixture}
\end{figure}

Equation~\eqref{equ:mixture} is known in the convex optimisation literature as a weighted \textit{infimal convolution}. Its properties are studied in \cite{bauschke_convex_analysis}, from which the following corollary becomes apparent. For completeness, its proof can be found in \ifdef{\extended}{Appendix~\ref{subsec:corollary_mixture_proof}}{the supplementary material too.}
\begin{corollary}[Mixture of regions]\label{corollary:mixture}
With the same notation as above,
\begin{equation}
    \regtradeoffindex{f}{m} = \cbr{\sum_{i=1}^n \alpha _i\begin{bmatrix}
        \beta_\mathrm{I}^i \\ \beta_\mathrm{II}^i
    \end{bmatrix} \ | \ \begin{bmatrix}
        \beta_\mathrm{I}^i \\ \beta_\mathrm{II}^i
    \end{bmatrix} \in \regtradeoffindex{f}{i} } := \sum_{i=1}^n \alpha_i\regtradeoffindex{f}{i}.
\end{equation}
\end{corollary}
In the cases that will be of interest to us, $f_i$'s are piecewise affine functions. This makes the computation of $f_m$ and thus $\regtradeoffindex{f}{m}$ possible through properties of \textit{convex conjugates} of piecewise affine functions~\brext{\cite{boyd_convex_optimization}}. Details of this computation are in
\ifdefined\extended
Appendix \ref{subsec:corollary_mixture_proof} and Appendix \ref{subsec:computation_piecewise_affine}.
\else
   the supplementary material again.
\fi

See Figure~\ref{fig:mixture} for an example of the mixture of two equally weighted DP regions.

\section{Heterogeneous Composition Theorems}\label{sec:main:results}
\subsection{Two Pure DP Constraints}
We state the theorem on heterogeneous composition (cf. Definition \ref{def:het_comp}) and the accompanying Algorithm~\ref{alg:het_comp}.
\begin{algorithm}[tb]
    \caption{Heterogeneous Composition for 2 $\eps$-DP constraints
    }
    \label{alg:het_comp}
    \begin{algorithmic}[1]
        \State \textbf{Input:} $\eps_1, \eps_2, x, y$
        \State Find the set $S(\eps_1,\eps_2;x,y)$ of all $(a^*,b^*) \in \Iintv{0,x} \times \Iintv{0, y}$ such that $\eps_{a^*,b^*}^{x,y} = \eps_1(x-2a^*)+\eps_2(y-2b^*) \geq 0$.
        \State (Optional, for efficiency) Remove all but one $(a^*,b^*)$ that has the same slope $\eps_{a^*,b^*}^{x,y}$ from the set $S(\eps_1,\eps_2;x,y)$.
        \For{$(a^*,b^*)$ \textbf{in} $S(\eps_1,\eps_2;x,y)$} compute $\delta_{a^*,b^*}^{x,y}$ as
            \begin{align*}
              \delta_{a^*,b^*}^{x,y} =\  \br{\frac{1}{e^{\eps_1}+1}}^x \br{\frac{1}{e^{\eps_2}+1}}^y \sum_{b=0}^y\sum_{a=a_0(b)}^x \binom{x}{a}\binom{y}{b}\cdot\\\br{e^{a\eps_1 + b\eps_2}- e^{\eps_1(2(x-a^*)-a) + \eps_2(2(y-b^*)-b)}}
            \end{align*}
            where
            $
                a_0(b) = \max\br{0,\lceil (y-b^*-b)\frac{\eps_2}{\eps_1} + (x-a^*) \rceil}.
            $
        \EndFor
        \State Intersect the regions:
        \begin{align*}
        \regheterdp{(\eps_1, \eps_2)}{(0,0)}{x,y} = \bigcap_{(a^*,b^*) \in S(\eps_1,\eps_2;x,y)} \regdp{\eps_{a^*,b^*}^{x,y}}{\delta_{a^*,b^*}^{x,y}}.
    \end{align*}
        \State \textbf{Output:} $\regheterdp{(\eps_1, \eps_2)}{(0,0)}{x,y}$
    \end{algorithmic}
\end{algorithm}

\begin{theorem}
\label{thm:hetertwo}
Let $\eps_1, \eps_2 > 0$, and $x,y \in \mathbb{N}$. The exact privacy region of the composition of $x$ $(\eps_1,0)$-DP and $y$ $(\eps_2,0)$-DP mechanisms $\regheterdp{(\eps_1, \eps_2)}{(0,0)}{x,y}$ is computed by Algorithm~\ref{alg:het_comp}.
\end{theorem}
To prove this, define distributions $P_i^1$ on $\cbr{0,3}$ and $P_i^2$ on $\cbr{1,2}$: 
\begin{equation*}
     P_i^1(x) = \begin{cases}
        \frac{e^{\eps_1}}{e^{\eps_1} + 1} &\text{ if } (i = 0, x=0) \text{ or }(i=1, x= 3),\\
        \frac{1}{e^{\eps_1} + 1} &\text{ if } (i = 0, x=3) \text{ or }(i=1, x= 0),
    \end{cases}
\end{equation*}
\vspace{1pt}
\begin{equation*}
    P_i^2(x) = \begin{cases}
        \frac{e^{\eps_2}}{e^{\eps_2} + 1} &\text{ if } (i = 0, x=1) \text{ or }(i=1, x= 2),\\
        \frac{1}{e^{\eps_2} + 1} &\text{ if } (i = 0, x=2) \text{ or }(i=1, x= 1).
    \end{cases}
\end{equation*}
For $j \in \cbr{1,2}$, let the mechanism $M^j$ output $X_0^j \sim P_0^j$ in the case of the null hypothesis, $X_1^j \sim P_1^j$ otherwise. Thus $M^j$ is binary randomised response~\brext{\cite{dwork2006calibrating}}, which achieves the whole of the $\eps_j$-DP region~\brext{\cite{compositiontheorem}}. Let $M := M^{x,y}$ be the composition of $x$ replicas of $M^1$ concatenated with $y$ replicas of $M^2$. Then $M$ outputs $X_0 = ((X_0^1)^x,(X_0^2)^y) \sim \Tilde{P}_0 = (P_0^1)^x(P_0^2)^y$ in the case of the null hypothesis, and $X_1 = ((X_1^1)^x,(X_1^2)^y) \sim \Tilde{P}_1 = (P_1^1)^x(P_1^2)^y$ otherwise, where $\Tilde{P}_0$ and $\Tilde{P}_1$ are distributions on $\Iintv{0,3}^{x+y}$.
It remains to compute the privacy region of $M$ and to show that it is the largest composition region in this case. This is done in a similar fashion as to~\cite{compositiontheorem,murtagh2015complexity}, applying Lemma~\ref{lem:domination} and Remark~\ref{rem:partial_converse}.
\ifdefined\extended
The details are in Appendix~\ref{subsec:proof_heter}.
\else
   Due to space constraints, we leave the details to the supplementary material.
\fi

Unlike~\cite{murtagh2015complexity}, which, for a given $\delta_i$, return the corresponding $\eps_i$, Algorithm \ref{alg:het_comp} yields a closed form of the heterogeneous composition region, providing all $(\eps_i,\delta_i)$ pairs defining the region. Furthermore, \cite{murtagh2015complexity} prove the existence of an $O(k^3 \log(k^2))$ algorithm to compute the approximate heterogeneous composition with $2$ constraints for a given $\delta$ to find its single corresponding $\eps$ in the final region; Algorithm~\ref{alg:het_comp} finds all $(\eps,\delta)$ pairs forming the exact heterogeneous composition region in $O(k^4)$ operations.
\begin{remark}\label{remark:heter_extension}
The heterogeneous composition with more than 2, e.g. 3 or 4 constraints can be computed in a similar manner as in Algorithm \ref{alg:het_comp}, in respectively $O(k^6)$ and $O(k^8)$ time.
\end{remark}

\subsection{Generalizing to $n$ Approximate DP Constraints}\label{subsec:heter_comp_approx}

We state the lemma on the composition of heterogeneous approximate DP mechanisms. The expression takes a simple form as a mixture of the composition of heterogeneous pure DP mechanisms and the full privacy region.

\begin{lemma}\label{lemma:heter_approx_dp_comp}
Let $M_1, \ldots, M_k$ be mechanisms such that $M_i$ is $(\eps_i,\delta_i)$-DP, where $\eps_i \in \R_+$, $\delta_i \in [0,1]$, for $i \in \Iintv{1,k}$. Then the privacy region of the adaptive composition of these mechanisms is included in
\begin{equation}
\regheterdpgen{\boldeps,\bolddelta} = \tilde{\delta} \regdp{0}{1} + (1-\tilde{\delta}) \regheterdpgen{\boldeps, \boldsymbol{0}}
\end{equation}
where\begin{equation}
\tilde{\delta} = 1-\prod_{i \in \Iintv{1,k}}(1-\delta_i),
\end{equation}
and there exists $(\eps_i,\delta_i)$-DP mechanisms $\cbr{M_i}_{i=1}^k$ such that their heterogeneous composition region is exactly $\regheterdpgen{\boldeps,\bolddelta}$.
\end{lemma}

\section{Composition Theorem for Multiple Simultaneous DP Constraints}\label{sec:multiDP}
In this section, we study the $k$-fold simultaneous $n$-DP composition regime, where the mechanism composed with itself admits $n$ DP constraints, and $k\in\mathbb{N}^*$.
\begin{assumption}\label{assumption:main_thm}
Throughout this section, we assume that all $n$ DP constraints are active and ordered. Ordered means that $\eps_1 > \eps_2 > \ldots > \eps_n$. Active means that for each $(\eps_i,\delta_i) \in (\boldeps, \bolddelta)$, there exists an nonempty open set $J_i \subseteq [0,1]$ such that, for all $t \in J_i$, 
\begin{equation*}
    f_{\eps_i,\delta_i}(t) > f_{\eps_j,\delta_j}(t), \forall j \in \Iintv{1,n} \setminus \{i\}.
\end{equation*}
This condition implies $f_{\boldeps,\bolddelta}(t) = f_{\eps_i,\delta_i}(t)$ when $t \in J_i$.
\end{assumption}
For example, in the case $n=2$, letting $\boldeps = (\eps_1, \eps_2) \in (\R_+)^2$ and $\bolddelta = (\delta_1,\delta_2) \in [0,1)^2$, the assumption holds if and only if $\delta_1 < \delta_2 \text{ and } (1-\delta_1)(1+e^{\eps_2}) < (1-\delta_2)(1+e^{\eps_1})$, making both $(\eps_i,\delta_i)$-DP constraints active.
\begin{remark}\label{remark:intersection_single_dp}
A first upper bound of the $n$-DP $k$-composition privacy region is the intersection of the privacy regions for each DP guarantee, i.e. $
\regcomposedp{\boldeps}{\bolddelta}{k} \subseteq \bigcap_{i=1}^{n} \regcomposedp{\eps_i}{\delta_i}{k}$, known thanks to~\cite{compositiontheorem}.  
\end{remark}
Remark~\ref{remark:intersection_single_dp} is the application of the optimal single-DP composition result from~\cite{compositiontheorem}. It gives a first baseline for our main composition result. This baseline can be improved by leveraging the total variation bound induced by DP, as follows:
\begin{remark}\label{remark:intersection_dptv}
As discussed in~\cite{dptv}: Let $\eta = \delta_n + (1-\delta_n)\frac{e^{\eps_n}-1}{e^{\eps_n}+1}$. Then, $\regcomposedp{\boldeps}{\bolddelta}{k} \subseteq \bigcap_{i=1}^{n} \regcomposedp{\Tilde{\boldeps}_i}{\Tilde{\bolddelta}_i}{k}$, where $\Tilde{\boldeps}_i = (\eps_i, 0)$ and $\Tilde{\bolddelta}_i = (\delta_i,\eta)$.
\end{remark}
Remark~\ref{remark:intersection_dptv} is the best bound we are able to obtain with previous work: we interpret the main result from~\cite{dptv} as a composition theorem for double-DP constrained mechanisms where the second DP constraint has $\eps_2 = 0$.

\noindent In our main composition result, we derive the exact $n$-DP composition privacy region, which improves on Remarks~\ref{remark:intersection_single_dp} and~\ref{remark:intersection_dptv}.

\begin{theorem}\label{thm:main_gen}
Let $\boldeps = (\eps_i)_{i=1}^n \in (\R_+)^n$ and $\bolddelta = (\delta_i)_{i=1}^n \in [0,1]^n$ such that all $(\eps_i,\delta_i)$-DP constraints are active and ordered. Then the privacy region of the composition of $k$ mechanisms which are $(\eps_i, \delta_i)$-DP for $i \in \Iintv{1,n}$ is
\begin{align*}
\regcomposedp{\boldeps}{\bolddelta}{k} = \tilde{\delta} \regdp{0}{1} + (1-\tilde{\delta})\sum_{\substack{\boldsymbol{j} \in \Iintv{0,k}^n\\ \sum_{i=1}^n j_i = k}} \omega_{\boldsymbol{j}}\regheterdpsingleparam{\boldeps,\boldsymbol{0}}{\boldsymbol{j}}
\end{align*}
for $\omega_{\boldsymbol{j}} = \binom{k}{j_1,\ldots,j_n}\prod_{i=1}^n\alpha_i^{j_i}$ for $\alpha_i =  \sigma_{i} - \sigma_{i+1}$, $\tilde{\delta} = 1 - (1-\delta_1)^k$ and
\begin{align*}
    \sigma_i &= \frac{e^{\eps_{i-1}}(1 - \delta_{i}) - e^{\eps_{i}}(1 - \delta_{i-1}) + (\delta_{i-1} - \delta_{i})}{(e^{\eps_{i-1}} - e^{\eps_{i}})(1-\delta_{1})}, \forall i \in [2,n] \\
    \sigma_1 &= 1, \ \sigma_{n+1} = 0.
\end{align*}
\end{theorem}

In the proof, we first construct a mechanism that satisfies all $(\eps_i,\delta_i)$-DP constraints and has the biggest possible privacy region. Our construction is similar to Algorithm 2 \ifdef{\extended}{in~\cite{compfdp}}{by \cite{compfdp}}. We then calculate the exact composition region of this mechanism and prove that this is the largest privacy region.

\begin{figure}[tb]
    \centering
    \resizebox{.6\linewidth}{!}{\input{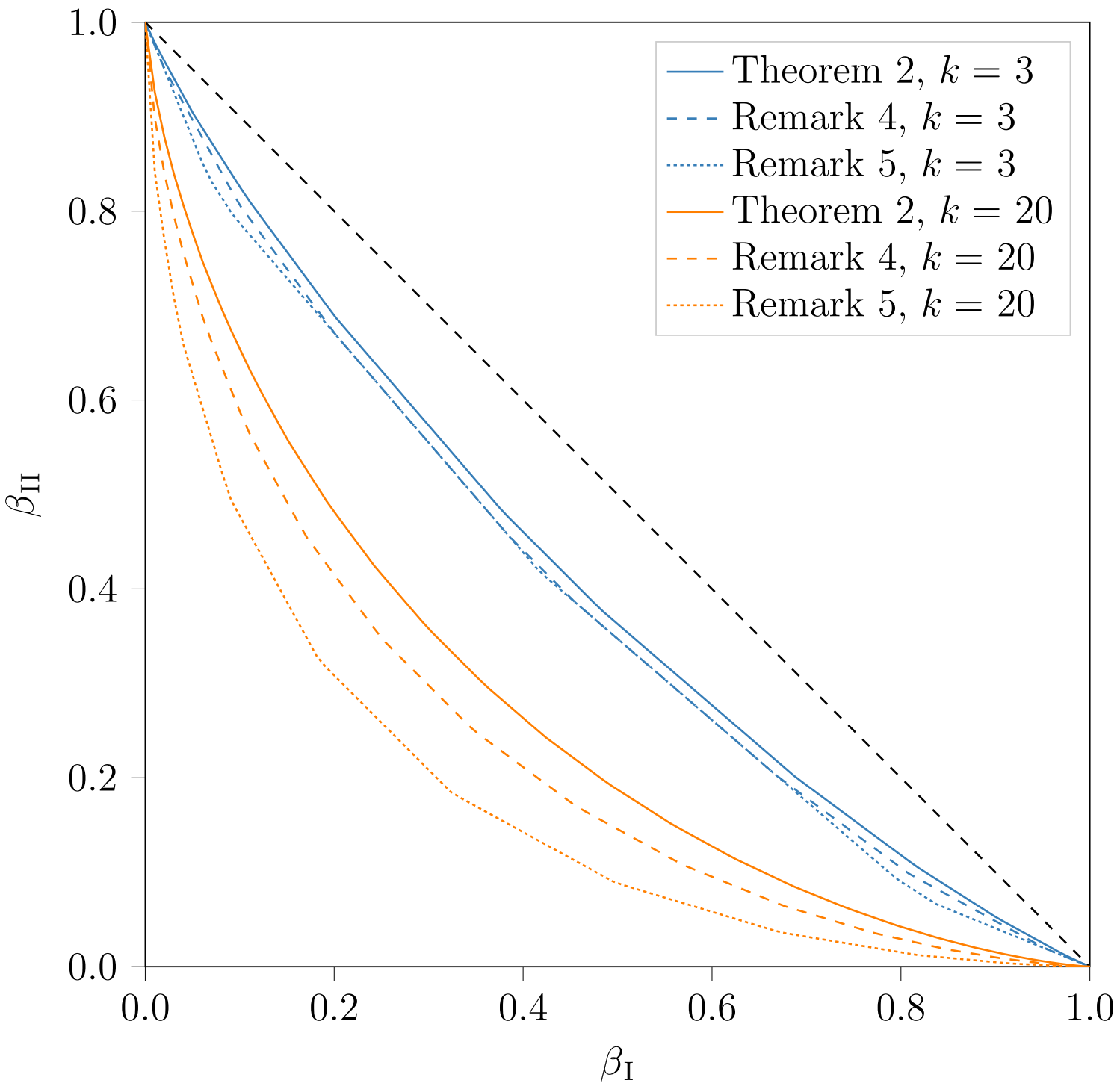}}
    \caption{The privacy region of $(\boldeps, \bolddelta)$-DP under $k$-fold composition with $\boldeps = (0.3, 0.15)$, $\bolddelta = (0, 0.02)$ and $k \in \{3, 20\}$, as computed according to our result (Theorem \ref{thm:main_gen}) and prior works in Remarks \ref{remark:intersection_single_dp} and \ref{remark:intersection_dptv}. It is apparent that the previous bounds are close to the exact privacy region in the high privacy regime and with small $k$. As $k$ increases, these approximations worsen. }
    \ifdef{\extended}{}{Alt text: Line graph illustrating the privacy region of epsilon and delta differential privacy under three-fold and twenty-fold composition, comparing the exact region calculated by Theorem \ref{thm:main_gen} against prior bounding methods.}
    \label{fig:main_theorem_comparison}
\end{figure}

See Figure~\ref{fig:main_theorem_comparison} for a comparison of the bounds given by Remarks~\ref{remark:intersection_single_dp} and~\ref{remark:intersection_dptv} with the exact privacy region computed in Theorem~\ref{thm:main_gen} when $n= 2$. Examples of composition regions for $n > 2$ are given in the next sections.

\section{Approximating $f$-DP Composition}\label{sec:fdp}
In the following, we algorithmically approximate the $k$-composition of a trade-off function $f$, yielding both lower and upper privacy bounds\footnote{The corresponding code is public on github at {https://go.epfl.ch/multiDP}.}. This is done by approximating $f$ itself from below by an $n$-DP trade-off function $f_{\boldeps^-,\bolddelta^-}$, and same from above by $f_{\boldeps^+,\bolddelta^+}$, then computing the $k$-composition of each using Theorem~\ref{thm:main_gen}. For a given norm $\norm{\cdot}$, the function $f_{\boldeps^-,\bolddelta^-}$ is defined by\begin{equation}
    f_{\boldeps^-, \bolddelta^-} \in\arg\min_{\substack{(\boldeps, \bolddelta) \in (\bbR_+)^n \times [0,1]^n\\ 0 \leq  f_{\boldeps, \bolddelta} \leq f} } \norm{f-f_{\boldeps,\bolddelta}}\label{equ:approx_below}
\end{equation} and, similarly, $f_{\boldeps^+,\bolddelta^+}$ is defined by\begin{equation}
    f_{\boldeps^+,\bolddelta^+} \in \arg\min_{\substack{(\boldeps, \bolddelta) \in (\bbR_+)^n \times [0,1]^n\\ 1 \geq f_{\boldeps, \bolddelta} \geq f} } \norm{f_{\boldeps,\bolddelta} - f}\label{equ:approx_above}.
\end{equation}

The $f$-DP framework~\brext{\cite{fdp}} provides central-limit like approximate composition upper and lower privacy bounds, which become tight asymptotically in the number of composed mechanisms. These privacy bounds are given in terms of  $G_\mu = f(\mc{N}(0,1), \mc{N}(\mu,1))$ Gaussian trade-off functions and require the computation of information-theoretic quantities about the composed trade-off functions. Our analyses circumvent the latter and provide guarantees in terms of more familiar $(\eps,\delta)$-DP regions. 

We compute these approximations for both $||\cdot|| = ||\cdot||_1$ and $||\cdot|| = ||\cdot||_\infty$. To do so, we reduce the infinite dimensional problems defined in Equations~\eqref{equ:approx_below} and~\eqref{equ:approx_above} to the optimal selection of finitely many tangent points or knots, through an easier optimisation problem. The details can be found in \ifdef{\extended}{Appendix \ref{subsec:proofs_fdp_approx}}{the supplementary material}.

\begin{figure}[tb]
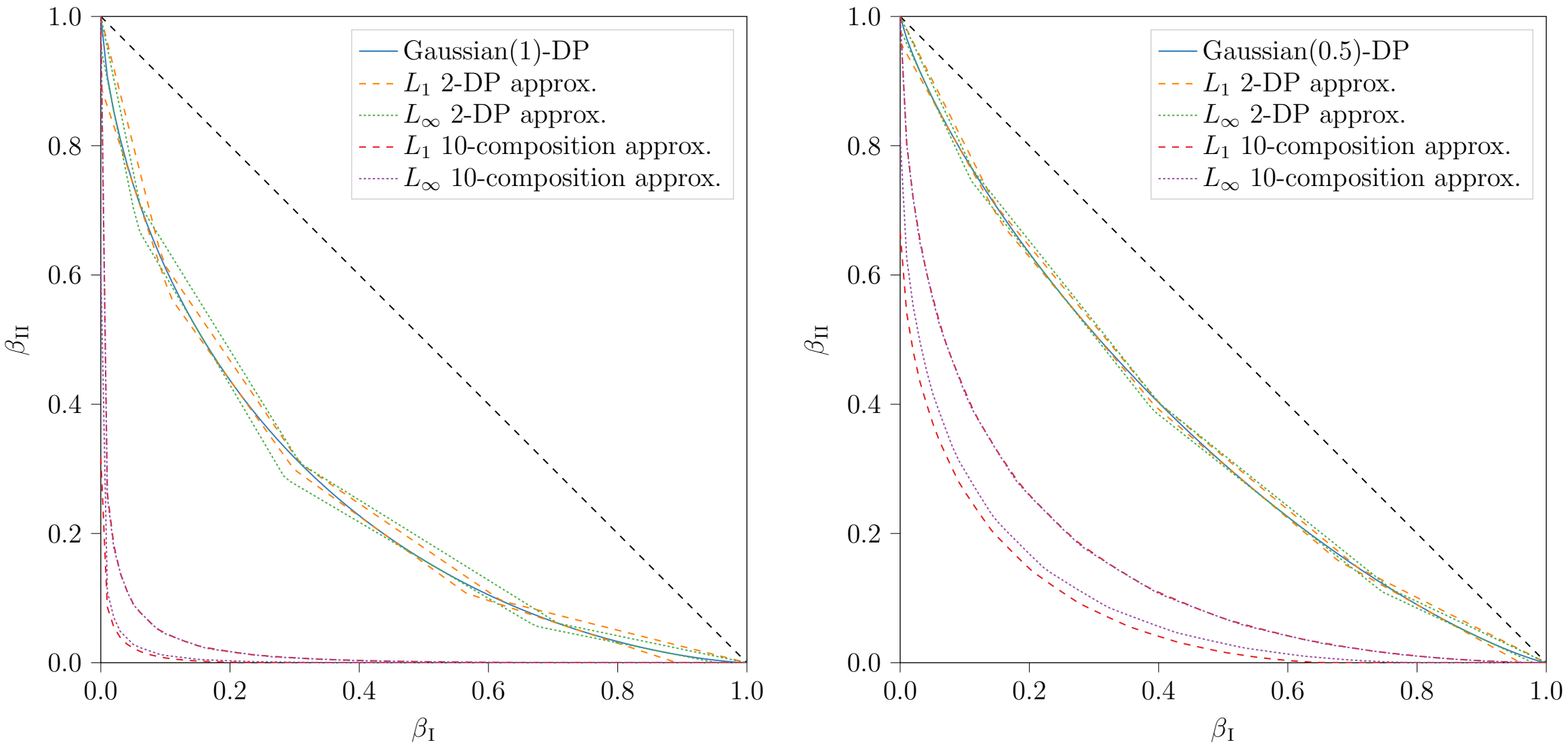

    \centering
    \resizebox{.45\linewidth}{!}{\input{assets/gaussian_tradeoff_approx_multip_norms_bigmu.tex}}
    \resizebox{.45\linewidth}{!}{\input{assets/gaussian_tradeoff_approx_multip_norms_smallmu.tex}}
    \caption{Comparisons of the $L_1$ and $L_\infty$ approximations of the privacy region of the Gaussian$(\mu = 1)$ mechanism on the left, and of the Gaussian$(\mu = 0.5)$ mechanism on the right, along with lower and upper bounds of their 10-compositions.
    }
    \ifdef{\extended}{}{Alt text: Two line graphs displaying the 1 and infinity norm approximations of the privacy region for two Gaussian mechanisms, alongside lower and upper bounds of their ten-fold compositions.}
    \label{fig:fdp_approx}
\end{figure}
\begin{figure}[tb]
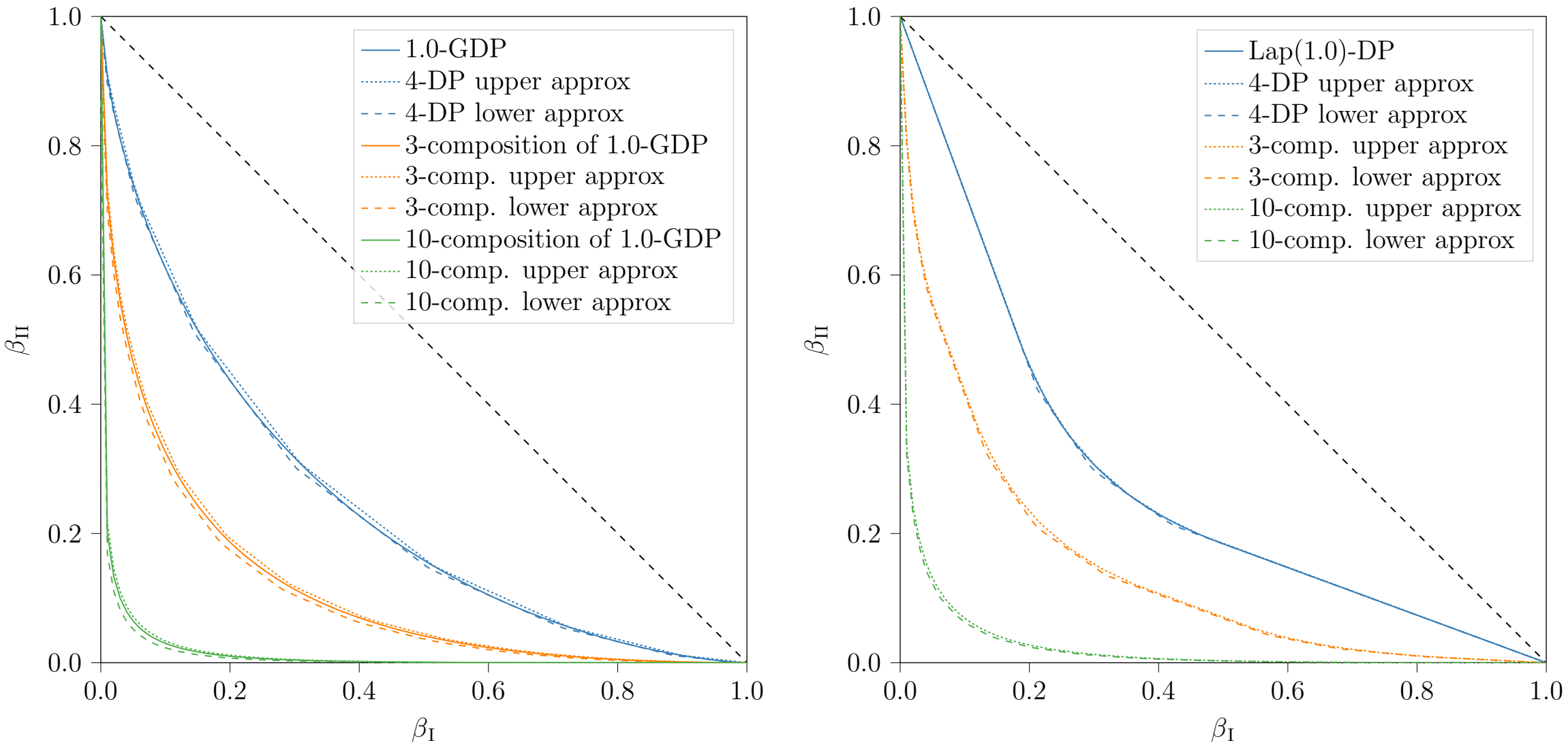

    \centering
    \resizebox{.45\linewidth}{!}{\input{assets/gaussian_compos_approx_multi_k.tex}}
    \resizebox{.45\linewidth}{!}{\input{assets/laplace_compos_approx_multi_k.tex}}
    \caption{Evolution of composition approximation quality as a function of the number of mechanisms composed. The left figure shows the approximation of the Gaussian mechanism's privacy region, with $\mu=1$: 1-GDP. Its $k$-compositions, which are themselves Gaussian mechanisms with $\mu' = \mu\sqrt{k}$, is also plotted for $k \in \cbr{3,10}$. These compositions are approximated by first finding the $L_\infty$-optimal lower and upper constraints of the 1-GDP region then using Theorem~\ref{thm:main_gen}. The same is done for the Laplace mechanism's privacy region on the right, with the difference that its exact composition regions are not computed.
    }
    \ifdef{\extended}{}{Alt text: Two line graphs depicting the evolution of composition approximation quality as a function of the number of composed mechanisms for Gaussian and Laplace mechanisms.} 
    \label{fig:comp_approx}
\end{figure}

In Figure~\ref{fig:fdp_approx}, we obtain empirically close lower and upper bounds on the trade-off functions of two instances of the Gaussian mechanisms through $n$-DP with a small $n = 2$. We then use Theorem~\ref{thm:main_gen} on these bounds to compute lower and upper approximations of these mechanisms' self-composition privacy regions: $f_{\boldeps^-,\bolddelta^-}^{\otimes k}$ and $f_{\boldeps^+,\bolddelta^+}^{\otimes k}$. The inherent nonzero $\delta$ guarantee due to the Gaussian trade-off function worsens both $L_1$ and $L_\infty$ lower approximation guarantees after composition. The $L_\infty$ approximation yields a slightly better lower bound in the mid-privacy $\mu = 0.5$ regime than $L_1$, due to its smaller $\delta$. This is not observed in the low-privacy $\mu=1$ regime where both lower bounds essentially have the same $\delta$ guarantee. In the low privacy regime, we observe that the lower and upper bounds match again between norms. This comparison suggests that the choice of the norm when computing the $n$-DP approximation of a trade-off function $f$ only matters in the medium privacy regime.
In the Laplace case, as can be seen in Figures~\ref{fig:comp_approx} and~\ref{fig:subsampled_approx}, the $L_\infty$ approximation yields almost exact composition regions, with matching lower and upper bounds, and so does the $L_1$ approximation. This is thanks to the $n$-DP approximations of the Laplace mechanism being close to pure DP, almost intersecting the $y$-axis at the point $(0,1)$ in Figure~\ref{fig:comp_approx}.

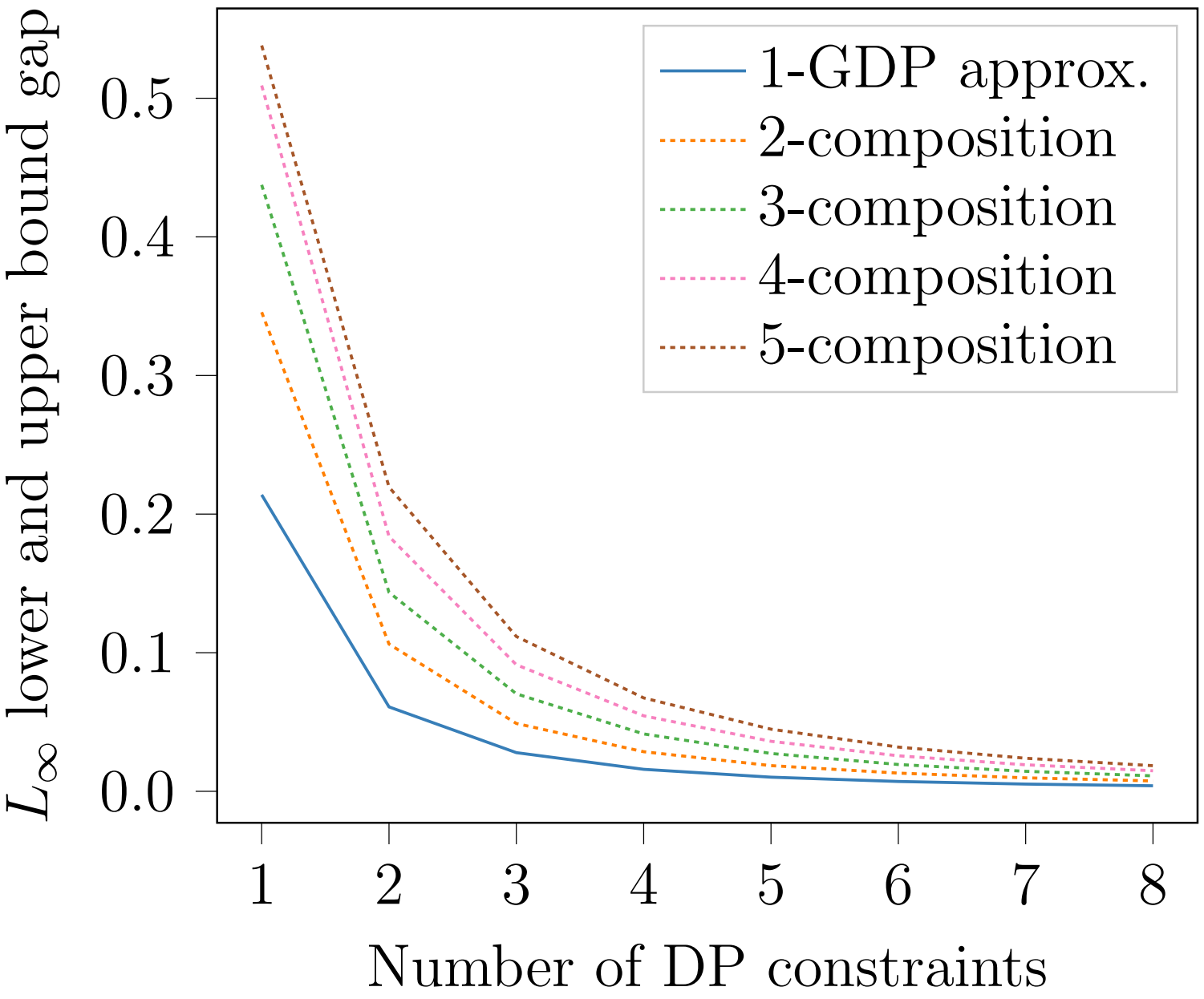
\begin{figure}[tb]
    \centering
    \resizebox{.6\linewidth}{!}{
\begin{tikzpicture}

\definecolor{darkgray176}{RGB}{176,176,176}
\definecolor{darkorange2551270}{RGB}{255,127,0}
\definecolor{hotpink247129191}{RGB}{247,129,191}
\definecolor{lightgray204}{RGB}{204,204,204}
\definecolor{mediumseagreen7717574}{RGB}{77,175,74}
\definecolor{sienna1668640}{RGB}{166,86,40}
\definecolor{steelblue55126184}{RGB}{55,126,184}

\begin{axis}[
legend cell align={left},
legend style={fill opacity=0.8, draw opacity=1, text opacity=1, draw=lightgray204},
tick align=outside,
tick pos=left,
x grid style={darkgray176},
xlabel={Number of DP constraints},
xmin=0.65, xmax=8.35,
xtick style={color=black},
xtick={0,1,2,3,4,5,6,7,8,9},
xticklabels={
  \(\displaystyle {0}\),
  \(\displaystyle {1}\),
  \(\displaystyle {2}\),
  \(\displaystyle {3}\),
  \(\displaystyle {4}\),
  \(\displaystyle {5}\),
  \(\displaystyle {6}\),
  \(\displaystyle {7}\),
  \(\displaystyle {8}\),
  \(\displaystyle {9}\)
},
y grid style={darkgray176},
ylabel={\(\displaystyle L\)\textsubscript{\(\displaystyle \infty\)} lower and upper bound gap},
ymin=-0.0227020550800184, ymax=0.564785483764178,
ytick style={color=black},
ytick={-0.1,0,0.1,0.2,0.3,0.4,0.5,0.6},
yticklabels={
  \(\displaystyle {\ensuremath{-}0.1}\),
  \(\displaystyle {0.0}\),
  \(\displaystyle {0.1}\),
  \(\displaystyle {0.2}\),
  \(\displaystyle {0.3}\),
  \(\displaystyle {0.4}\),
  \(\displaystyle {0.5}\),
  \(\displaystyle {0.6}\)
}
]
\addplot [semithick, steelblue55126184]
table {%
1 0.213907175062569
2 0.0609001068773026
3 0.0279035920203763
4 0.0158668776064003
5 0.0102028963503835
6 0.00710166063592266
7 0.00522374392980207
8 0.00400192395835414
};
\addlegendentry{1-GDP approx.}
\addplot [semithick, darkorange2551270, dash pattern=on 1pt off 1pt]
table {%
1 0.345648091891295
2 0.106222644313126
3 0.0489408310850559
4 0.0285665440776899
5 0.018538662308023
6 0.0131376035428312
7 0.00972554843398643
8 0.00748618022195646
};
\addlegendentry{2-composition}
\addplot [semithick, mediumseagreen7717574, dash pattern=on 1pt off 1pt]
table {%
1 0.437522279829448
2 0.143536079298056
3 0.0703413169722261
4 0.0414011640477551
5 0.0272993155140844
6 0.0193446524872188
7 0.0144271823497673
8 0.0111551164955098
};
\addlegendentry{3-composition}
\addplot [semithick, hotpink247129191, dash pattern=on 1pt off 1pt]
table {%
1 0.50920792732483
2 0.183863139222427
3 0.0913142655545564
4 0.0544691988055435
5 0.0360811558718556
6 0.0256328976453284
7 0.019139640731474
8 0.0148237831945818
};
\addlegendentry{4-composition}
\addplot [semithick, sienna1668640, dash pattern=on 1pt off 1pt]
table {%
1 0.538081504725805
2 0.219522841302784
3 0.111694388751776
4 0.0673812447445267
5 0.0448296997274277
6 0.0319160766322184
7 0.0238530617805564
8 0.0184907619160731
};
\addlegendentry{5-composition}
\end{axis}

\end{tikzpicture}}
    \caption{Reduction of the gap between lower and upper composition bounds, as a function of the number of DP constraints used for $1$-GDP approximation. 
    }
    \ifdef{\extended}{}{
    Alt text: Line graph showing the reduction of the gap between infinity norm lower and upper composition bounds as the number of differential privacy constraints used for Gaussian tradeoff function approximation increases.
    }
    \label{fig:comp_approx_plot}
\end{figure}

Interestingly, as can be observed in Figure~\ref{fig:comp_approx}, the approximation error does not grow significantly as a function of the number of composed mechanisms. This is further confirmed in Figure~\ref{fig:comp_approx_plot}, in which the $n$-DP lower and upper $L_\infty$-approximations of $1$-GDP $f_{\boldeps^-,\bolddelta^-}^{(n)}$ and $f_{\boldeps^+, \bolddelta^+}^{(n)}$ are computed, then composed with themselves $k$ times using Theorem~\ref{thm:main_gen}, yielding $\br{f_{\boldeps^-,\bolddelta^-}^{(n)}}^{\otimes k}$ and $\br{f_{\boldeps^+, \bolddelta^+}^{(n)}}^{\otimes k}$. Then, the composition margins $\norm{\br{f_{\boldeps^-,\bolddelta^-}^{(n)}}^{\otimes k} - \br{f_{\boldeps^+, \bolddelta^+}^{(n)}}^{\otimes k}}_\infty$ are plotted as functions of $n$. With sufficiently many DP constraints used for the initial $f$-DP approximation, the gap between the lower and upper composition approximations, as a function of $n$, rapidly closes.

\section{Applications}\label{sec:applications}
\subsection{Differential Privacy Against Timing Attacks}
In this section, we present a direct application of Theorem~\ref{thm:hetertwo}, shining light on a practical case where computing the privacy region of the composition of mechanisms with heterogeneous DP guarantees is desirable.\\
A common implementation challenge of DP programs is to be resilient to timing attacks. Indeed, without proper countermeasures, a program whose output is DP might actually reveal its input through its runtime. Take for example the following mechanism $M: \cbr{0,1} \to \cbr{0,1}$ such that \begin{equation}
    M(X) = \begin{cases}
        X &\text{with probability } \frac{1}{2},\\
        1-X &\text{with probability } \frac{1}{2}. 
    \end{cases}
\end{equation}The output $M(X) \sim \text{Ber}\br{\frac{1}{2}}$ is perfectly private, i.e. $0$-DP. However, the naïve implementation of $M$ adds one instruction $1-X$ in the case of a bit flip with respect to the output $X$ when no bit flip occurs. Hence, the runtime together with the output deterministically reveal the input.\\ 
In~\cite{dptimingattacks}, the authors develop a framework to protect against such timing attacks.  
\begin{definition}[Program runtime,~\cite{dptimingattacks}]
    Let $M: \calX^n \to \calY$ be a mechanism. We denote the (possibly random) runtime of $M$ on input $X \in \calX^n$ by $T_M(X)$.
\end{definition}
Hence, to consider timing attacks from the adversary's point of view, each query $M(X)$ is augmented by an adaptively composed query $\Tilde{M}(X, M(X)) = T_M(X)$ conditioned on $M(X)$.\\
Typical timing privacy mechanisms involve random time additions to the runtime. Thus, timing privacy comes at the expense of program efficiency, unlike output privacy which requires trading program utility. This justifies requiring different sets of privacy guarantees for both kinds of privacy leakages, i.e. we may ask of $M(X)$ to be $(\eps_1,\delta_1)$-DP and of $\Tilde{M}(X, M(X))$ to be $(\eps_2, \delta_2)$-DP with $(\eps_1, \delta_1) \neq (\eps_2, \delta_2)$. Then, the heterogeneous composition region $M \circ \Tilde{M}$ can be computed using Theorem~\ref{thm:hetertwo} and Lemma~\ref{lemma:heter_approx_dp_comp} as follows, setting $x=y=1$.
\begin{corollary}\label{corollary:two_approx_dp_comp}
Let $\eps_1, \eps_2 \in \R_+$, $\delta_1, \delta_2 \in [0,1]$, and $x,y \in \mathbb{N}$. The exact privacy region of the composition of $x$ $(\eps_1,\delta_1)$-DP and $y$ $(\eps_2,\delta_2)$-DP mechanisms $\regheterdp{(\eps_1, \eps_2)}{(\delta_1,\delta_2)}{x,y}$ is \begin{equation}
\regheterdp{(\eps_1,\eps_2)}{(\delta_1,\delta_2)}{x,y} = \tilde{\delta} \regdp{0}{1} + (1-\tilde{\delta}) \regheterdp{(\eps_1, \eps_2)}{(0,0)}{x,y}
\end{equation}
where\begin{equation}
\tilde{\delta} = 1-(1-\delta_1)^x (1-\delta_2)^y
\end{equation}
and $\regheterdp{(\eps_1, \eps_2)}{(0,0)}{x,y}$ can be computed using Algorithm~\ref{alg:het_comp}.
\end{corollary}
Setting $x=y=k$, the privacy region of the $k$-composed mechanism $M$ along with its timing release $\Tilde{M}$, $\br{M \circ \Tilde{M}}^{\circ k}$, can also be computed through Corollary~\ref{corollary:two_approx_dp_comp}. Observe that the order $\tilde{M} \circ M$ or $M \circ \Tilde{M}$ does not matter (provided the definitions of $M$ and $\Tilde{M}$ are adapted accordingly) as the region computed through Theorem~\ref{thm:hetertwo} and consequently Corollary~\ref{corollary:two_approx_dp_comp} does not depend on the order of the mechanisms.

\subsection{Analysis of Private Stochastic Gradient Descent}
We apply the machinery developed so far to the study of private, or noisy stochastic gradient descent~\brext{\cite{abadi2016deep}}, given in Algorithm~\ref{alg:noisysgd}. A notation similar to Section 5 of~\cite{fdp} is employed: $L(\theta,d)$ is the loss function, with maximum gradient 2-norm $C$ and batch size $m$. The finite-time horizon is $T$ and the noise distribution is $\calZ$.

\begin{algorithm}[tb]
    \caption{Noisy stochastic gradient descent
    }
    \label{alg:noisysgd}
	\begin{algorithmic}[1]
	\State{\bf Input:} $D = \cbr{d_1,\ldots,d_n}$, $L(\theta, d)$, $\theta_1$, $C$, $T$, $m$, $\calZ$, $\cbr{\eta_t}$
		\For{$t = 1, \ldots, T$}
		\State {\bf Subsampling:}
		\Statex {\hspace{0.55cm}Uniformly sample $I_t\subseteq \{1, \ldots, n\}$ with batch size $m$}
		\For{$i\in I_t$}
			\Statex \hspace{1.1cm} {$v_t^{(i)} \gets \nabla_{\theta} L(\theta_t, d_i)$}		
			\Statex \hspace{1.1cm} {$\bar{v}_t^{(i)} \gets v_t^{(i)} / \max\big\{1, \|v_t^{(i)}\|_2/C\big\}$}
		\EndFor
        \State {\bf Noise addition and gradient step:}
        \Statex {\hspace{0.55cm}Generate noise $Z_t \sim \calZ$}
		\Statex \hspace{0.55cm} {$\theta_{t+1} \gets \theta_{t} - \eta_t \Big(\frac{1}{m} \sum_{i \in I_t}\bar{v}_t^{(i)}+Z_t\Big)$}
		\EndFor
		\State {\bf Output} $\theta_{T+1}$
	\end{algorithmic}
\end{algorithm}
In Definition~\ref{def:subsampling}, we define the subsampling operator and the privacy guarantee of the subsampled mechanism.
\begin{definition}[Subsampling operator,~\cite{fdp}]\label{def:subsampling}
Let $M$ be an $f$-DP mechanism. Let $p \in [0,1]$. Define the $p$-sampling mechanism $S$ to be $S_p(D)$, which uniformly randomly selects a sample of size $p|D|$ from $D$. Then $\Tilde{M} = M \circ S_p$ is the $p$-subsampling of mechanism $M$, and $\Tilde{M}$ is $\tilde{f}$-DP where $\tilde{f} := \subsample{p}{f}$.
\end{definition}
As argued in~\cite{fdp}, Algorithm~\ref{alg:noisysgd} is the $T$-repeated application of a mechanism $\theta_{t+1} = \Tilde{M}(D, \theta_t)$. Furthermore, $\Tilde{M}$ is $\subsample{\frac{m}{n}}{f}$-DP, where $f$ depends on $\calZ$.
In this setting, we have the following results, which are also attributed to \cite{fdp}.
\begin{remark}
Algorithm~\ref{alg:noisysgd} is $\br{\subsample{\frac{m}{n}}{f}}^{\otimes T}$-DP, i.e. its privacy region is included in the $T$-fold self-composition region of a $\subsample{\frac{m}{n}}{f}$-DP mechanism.
\end{remark}
\begin{remark}
Let $p \in [0,1]$, and let $f$ be symmetric trade-off function with unique fixed point $c$. Define $f_p(t) = pf(t) + (1-p)(1-t)$ for $t \in [0,1]$. Then, \begin{equation}
    \subsample{p}{f}(t) = \begin{cases}
        f_p(t), & t \in [0,c],\\
        c + f_p(c) - t, & t \in [c, f_p(c)], \\ 
        f_p^{-1}(t), & t \in [f_p(c),1].
    \end{cases}
\end{equation}
\end{remark}
In~\cite{fdp}, the authors focus on Berry-Esseen as well as asymptotic privacy bounds in the case where $\calZ$ is a properly scaled Gaussian distribution. In the following, we will be interested in approximating $\br{\subsample{\frac{m}{n}}{f}}^{\otimes T}$-DP guarantees for different $\calZ$ distributions, applying the ideas of Section~\ref{sec:fdp}. In particular, we are interested in the DP guarantees of Algorithm~\ref{alg:noisysgd} in the case where $\calZ$ is Laplace noise. This is useful when system designers desire a pure-DP guarantee for noisy SGD (e.g. \cite{kamathimprovedrates}). Laplace noise also has interesting sparsifying properties \brext{\cite{laplacegradientsparsification}}.

\begin{figure}[tb]
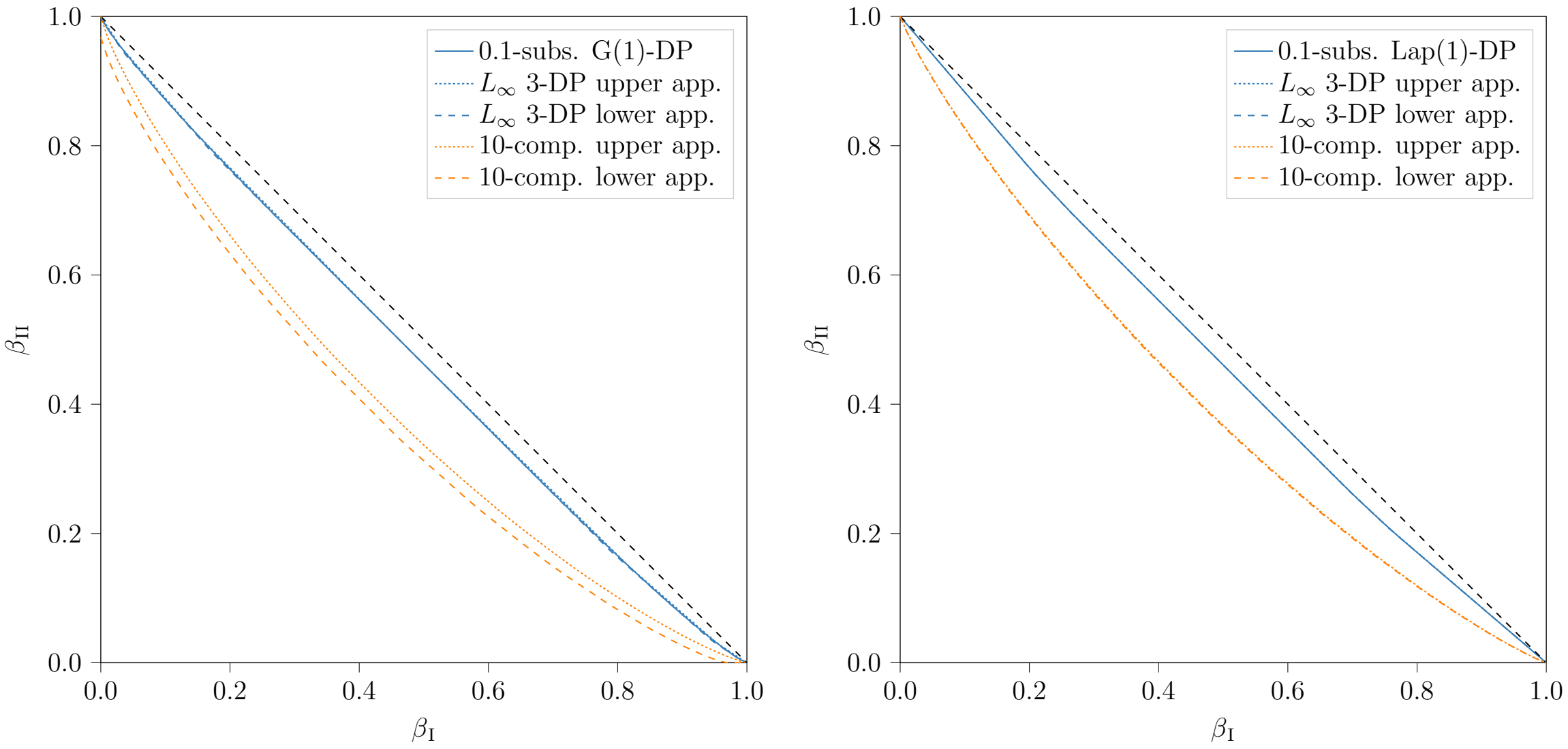

    \centering
    \resizebox{.45\linewidth}{!}{\input{assets/subs_gaussian_compos_approx.tex}}
   \resizebox{.45\linewidth}{!}{\input{assets/subs_laplace_compos_approx.tex}}
    \caption{Approximations of the privacy region of compositions of the $0.1$-subsampled Gaussian$(\mu = 1)$ mechanism on the left, and of the Laplace$(\eps=1)$ mechanism on the right.
    }
    \ifdef{\extended}{}{
    Alt text: Two line graphs presenting the approximations of the privacy region for compositions of 0.1 subsampled Gaussian and Laplace mechanisms.
    }
    \label{fig:subsampled_approx}
\end{figure}

\begin{figure}[tb]
    \centering
    \resizebox{.5\linewidth}{!}{\input{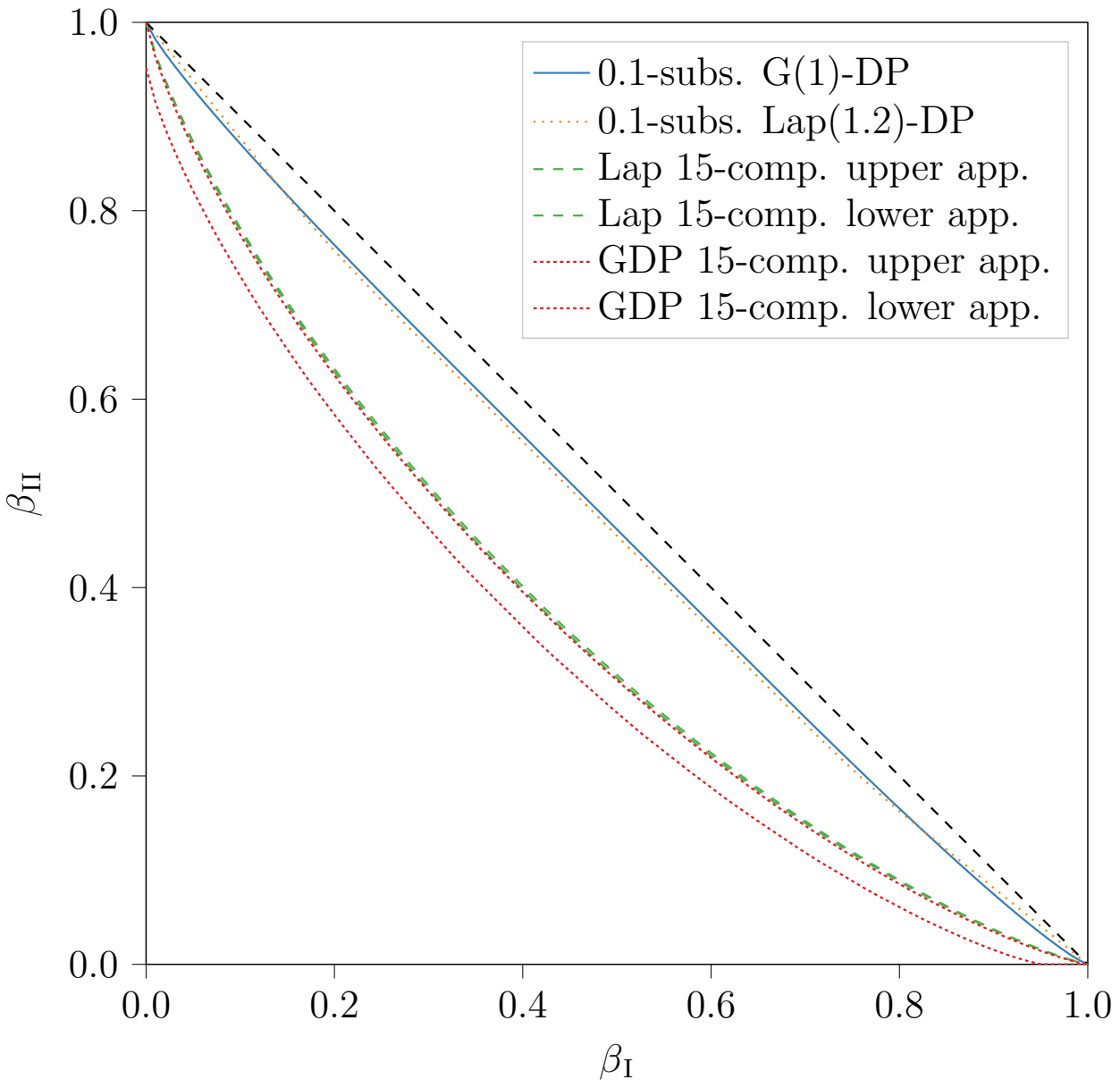}}
    \caption{Comparison of Laplace and Gaussian subsampled mechanisms' composed privacy regions. The parameters of both mechanisms are chosen such that their subsampled trade-off curves have almost equal $L_1$ norm. 
    }
    \ifdef{\extended}{}{
    Alt text: Line graph comparing the composed privacy regions of Laplace and Gaussian subsampled mechanisms showing that Laplace noise provides an at least as strong differential privacy guarantee as the Gaussian.
    }
    \label{fig:subsampled_comp}
\end{figure}

Figures~\ref{fig:subsampled_approx} and~\ref{fig:subsampled_comp} contain the results of the application of Section~\ref{sec:fdp} to the present problem. It is worth noting that just 3 DP constraints essentially perfectly capture the subsampled Laplace DP guarantee along with its compositions. The margin between lower and upper composition approximations for the Gaussian case can be reduced by increasing $n$ as previously argued (Figure~\ref{fig:comp_approx}). Lastly, observe in Figure~\ref{fig:subsampled_comp} that the 15-composed subsampled-Laplace curve sits above the upper approximation of the Gaussian one. The DP guarantee obtained through Laplace noise is thus stronger, though deciding which privacy mechanism to use requires examining the utility-privacy trade-off, with respect to a specified utility.

\section{Conclusion}\label{sec:conclusion}
In our work, we propose new composition theorems for heterogeneous composition and simultaneous $n$-DP constraint composition. We illustrate the intimate relationship between these settings and leverage our results to approximate $f$-DP composition regions. Lastly, we illustrated the developed machinery by applying it to timing attack protection and to the analysis of noisy stochastic gradient descent.

The natural next step is to consider the composition of mechanisms for which distinct sets of simultaneous multiple DP constraints $(\boldeps,\bolddelta)$ and $(\boldeps',\bolddelta')$ hold. We expect that more general region to have a similar formulation to Theorem~\ref{thm:main_gen} though with different coefficients $\omega_{\boldsymbol{j}}$, $\tilde{\delta}$ and heterogeneous composition regions $\regheterdpsingleparam{\boldeps,\boldeps'}{\boldsymbol{j}}$.

\section*{Generative AI Usage Disclosure}
Generative AI (ChatGPT, Gemini) was used to proofread this manuscript, to suggest corrections, as well as to write portions of the code producing the figures. All the outputs generated by AI were checked by the authors.

\section*{Acknowledgements}
We thank the anonymous reviewers of ISIT 2026 for their helpful comments on the conference version of this paper. This work is funded by the Swiss NSF grant number 211337.

\appendix
\section{Appendix}\label{sec:appendix}
\subsection{Proof of Lemma \ref{lem:mixture}}\label{subsec:mixture_lemma_proof}
Let $I$ be the index of the randomly selected binary hypothesis test, i.e. a random variable supported on $\Iintv{1,n}$ such that $P_I(i) = \alpha_i$. Observe that, by the mixture definition of $\calH_m$, for $x \in \cbr{0,1}$,\[
\cbr{\calH_m = x} \cap \cbr{I = i} = \cbr{\calH^i = x}.
\]

First, we compute $\calH_m$'s type-I and type-II errors in terms of the $n$ hypothesis tests' errors. Given a decision rule $\hat{\calH}_m:\mc{Y} \times \Iintv{1,n} \to \cbr{0,1}$, let $\hat{\calH}^i(y) = \hat{\calH}_m(y,i)$, we compute using the law of total probability
\begin{align*}
\beta_\text{I}^m(\hat{\calH}_m) &= \bbP[\hat{\calH}_m(Y,I) = 1|\calH_m = 0]\\
&= \sum_{i=1}^n P_I(i)\bbP[\hat{\calH}_m(Y,i) = 1|\calH_m = 0, I=i] \\
&=\sum_{i=1}^n \alpha_i \bbP[\hat{\calH}^i(Y) = 1|\calH^i= 0]\\
&= \sum_{i=1}^n \alpha_i \beta_\mathrm{I}^i(\hat{\calH}^i).
\end{align*}
Similarly, by swapping the roles of the hypotheses in each test, it follows from the same computation that
\begin{equation*}
\beta_\text{II}^m(\hat\calH_m) = \sum_{i=1}^n \alpha_i  \beta_\mathrm{II}^i(\hat\calH^i).
\end{equation*}
Then we proceed to compute the trade-off function of $\calH_m$.
\begin{align}
f_m(t) &= \inf_{\substack{\hat{\calH}_m: \mathcal{Y}\times\Iintv{1,n} \to \cbr{0,1}}} \cbr{\beta_\text{II}^m(\hat{\calH}_m)\ | \  \beta_\text{I}^m(\hat{\calH}_m) \leq t} \nonumber \\
&= \inf_{\substack{\hat{\calH}^i: \mathcal{Y} \to \cbr{0,1} \\ i \in \Iintv{1,n}}} \cbr{\sum_{i=1}^n \alpha_i \beta_\text{II}^i(\hat{\calH}^i) \ | \ \sum_{i=1}^n \alpha_i \beta_\text{I}^i(\hat{\calH}^i) \leq t} \label{beta_IIs} \\
&= \inf_{\substack{\hat{\calH}^i: \mathcal{Y} \to \cbr{0,1} \\ i \in \Iintv{1,n}}}  \cbr{\sum_{i=1}^n \alpha_i f_i(\beta_\text{I}^i(\hat{\calH}^i)) \ | \ \sum_{i=1}^n \alpha_i \beta_\text{I}^i(\hat{\calH}^i) \leq t}. \label{tradeoffs}
\end{align}
The last step follows by observing that $\beta_\text{II}^i(\hat{\calH}^i) \geq f_i(\beta_\text{I}^i(\hat{\calH}^i))$ for $i \in \Iintv{1,n}$ and all $\hat{\calH}^i: \mathcal{Y} \to \cbr{0,1}$, hence (\ref{beta_IIs}) $\geq$ (\ref{tradeoffs}). To see (\ref{beta_IIs}) $\leq$ (\ref{tradeoffs}): by the definition of the infimum, $\forall \eps > 0 \ \exists \hat{\calH}^i: \mathcal{Y} \to \cbr{0,1}$ such that $f_i(\beta_\text{I}^i(\hat{\calH}^i)) \geq \beta_\text{II}^i(\hat{\calH}^i) - \eps$, thus
\begin{align*}
    \inf_{\substack{\hat{\calH}^i:\ \mathcal{Y} \to \cbr{0,1} \\ i \in \Iintv{1,n}}} &\cbr{\sum_{i=1}^n \alpha_i f_i(\beta_\text{I}^i(\hat{\calH}^i)) \ | \ \sum_{i=1}^n \alpha_i \beta_\text{I}^i(\hat{\calH}^i) \leq t}\\ &\geq \\
    \inf_{\substack{\hat{\calH}^i:\ \mathcal{Y} \to \cbr{0,1} \\ i \in \Iintv{1,n}}} &\cbr{\br{\sum_{i=1}^n \alpha_i \beta_\text{II}^i(\hat{\calH}^i)} -\eps\ | \ \sum_{i=1}^n \alpha_i \beta_\text{I}^i(\hat{\calH}^i) \leq t} \label{beta_IIs}.
\end{align*}
Letting $\eps$ go to 0 yields (\ref{tradeoffs}) $\geq$ (\ref{beta_IIs}).

Lastly, by noting that the set over which the mixture of trade-off functions is minimised above depends on $\hat{\calH}^i$ only through $\beta_\text{I}^i(\hat{\calH}^i)$, we set $\beta_\text{I}^i(\hat{\calH}^i) = t_i$ for $i \in \Iintv{1,n}$ and the trade-off function becomes
\begin{equation*}
    f_m(t) =  \inf_{\substack{t_i \in [0,1], \ i \in \Iintv{1,n}\\ \sum_{i=1}^n \alpha_i t_i \leq t}} \sum_{i=1}^n \alpha_i f_i(t_i).
\end{equation*}
The infimum is taken over all $t_i \in [0,1]$ as $\beta_\text{I}^i(\hat{\calH}^i)$ can take all values in $[0,1]$ due to the possible non-determinism of $\hat{\calH}^i$.

The trade-off functions $f_i$ are continuous as argued in \cite{fdp}, thus the function of $n$ variables $g_\alpha(t_1, \ldots, t_n) = \sum_{i=1}^n \alpha_i f_i(t_i)$ is continuous over the set being minimised upon, which is $S_\alpha = \cbr{(t_1,\ldots,t_n) \in [0,1]^n | \sum_{i=1}^n \alpha_it_i \leq t}.$ Observe that $S_\alpha$ is a closed set, because it is the pre-image of the closed set $[0,t]$ by the continuous function $k_\alpha(t_1,\ldots,t_n) = \sum_{i=1}^n \alpha_i t_i$. Also, $S_\alpha$ is bounded as $S_\alpha \subseteq [0,1]^n$. Hence the function $g_\alpha$ attains its minimum by the intermediate value theorem. In other words, the inf is a min.
\begin{equation*}
    f_m(t) =  \min_{\substack{t_i \in [0,1], \ i \in \Iintv{1,n}\\ \sum_{i=1}^n \alpha_i t_i \leq t}} \sum_{i=1}^n \alpha_i f_i(t_i).
\end{equation*}
Next, we can restrict the search space to the $(t_1,\ldots,t_n)$ such that $\sum_{i=1}^n \alpha_it_i = t$. Indeed, assume the min is achieved by $(t_1,\ldots,t_n)$ such that $\sum_{i=1}^n \alpha_it_i := t^* < t$, which can only happen if $t > 0$. Also assume $\alpha_i \neq 0$, as otherwise, the $i^\text{th}$ hypothesis test can be ignored. Then, because $f_i$ are non-increasing by Proposition 2 of \cite{fdp}, the min value is also achieved by $c_\lambda = \br{c_{\lambda_i} := t_i + \frac{\lambda_i}{\alpha_i}(t-t^*)}_{i=1}^n \in [0,1]^n$ with $\lambda = (\lambda_i)_{i=1}^n \in [0,1]^n$ chosen such that $c_\lambda \in [0,1]^n$ and $\sum_{i=1}^n \lambda_i=1$ - we show the existence of such a $\lambda$ later. This is because we are adding a non-negative quantity to each coordinate of the arguments of $f_i$, and as such, since they are non-increasing, they will remain at their minimal values. Thus, $\sum_{i=1}^n \alpha_i f_i(c_{\lambda_i}) = \sum_{i=1}^n \alpha_i f_i(t_i) = \min_{\substack{t_i' \in [0,1], \ i \in \Iintv{1,n}\\ \sum_{i=1}^n \alpha_i t_i' \leq t}} \sum_{i=1}^n \alpha_i f_i(t_i').$ Also,
\begin{align*}
    \sum_{i=1}^n \alpha_i c_{\lambda_i} &= \sum_{i=1}^n\alpha_i t_i + \alpha_i\frac{\lambda_i}{\alpha_i}(t-t^*)\\ &= \br{\sum_{i=1}^n \alpha_i t_i} + \sum_{i=1}^n \lambda_i (t-t^*)\\
    &= t^* + t-t^*\\
    &= t.
\end{align*}
Hence the constraint $\sum_{i=1}^n \alpha_i t_i' \leq t$ can become the more specific constraint $\sum_{i=1}^n \alpha_i t_i' = t$ in the minimisation problem defining $f_m(t)$.

\noindent A $\lambda \in [0,1]^n$ such that $c_\lambda \in [0,1]^n$ exists. To show this, we simplify the constraints on $\lambda$.
\begin{align*}
&\exists \lambda \begin{cases}
    t_i + \frac{\lambda_i}{\alpha_i}(t-t^*) \in [0,1]  &i \in \Iintv{1,n}\\
    \lambda_i \in [0,1] &i \in \Iintv{1,n}\\
    \sum_{i=1}^n \lambda_i = 1
\end{cases}\\ \iff &\exists \lambda \begin{cases}
    \lambda_i \in \left[-\alpha_i\frac{t_i}{t-t^*},\alpha_i\frac{1-t_i}{t-t^*}\right]  &i \in \Iintv{1,n}\\
    \lambda_i \in [0,1] &i \in \Iintv{1,n}\\
    \sum_{i=1}^n \lambda_i = 1
\end{cases} \\
\iff &\exists \lambda \begin{cases}
    \lambda_i \in \left[0,\alpha_i\frac{1-t_i}{t-t^*}\right]  &i \in \Iintv{1,n}\\
    \lambda_i \in [0,1] &i \in \Iintv{1,n}\\
    \sum_{i=1}^n \lambda_i = 1
\end{cases} \\
\iff &\exists \lambda \begin{cases}
    \lambda_i \in \left[0,\min\br{1,\alpha_i\frac{1-t_i}{t-t^*}}\right]  &i \in \Iintv{1,n}\\
    \sum_{i=1}^n \lambda_i = 1.
\end{cases} 
\end{align*}
Let $\mc{S} = \prod_{i=1}^n \left[0,\min\br{1,\alpha_i\frac{1-t_i}{t-t^*}}\right]$. Define $\sigma: \mc{S} \to \bbR$ such that $\sigma(\lambda) = \sum_{i=1}^n \lambda_i$. Also let $\lambda^* = \br{\min\br{1,\alpha_i\frac{1-t_i}{t-t^*}}}_{i=1}^n \in \mc{S}.$
\begin{itemize}
    \item $\sigma(0^n) = 0.$
    \item If $\exists j \in \Iintv{1,n}$ such that $\min\br{1,\alpha_j\frac{1-t_j}{t-t^*}} = 1$, then $\sigma(\lambda^*) = \sum_{i=1}^n \min\br{1,\alpha_i\frac{1-t_i}{t-t^*}} := \sigma_1 \geq \min\br{1,\alpha_j\frac{1-t_j}{t-t^*}} = 1$.
    \item Else, 
    \begin{align*}
        \sigma(\lambda^*) &= \sum_{i=1}^n \alpha_i\frac{1-t_i}{t-t^*} \\
        &=  \frac{\sum_{i=1}^n \alpha_i-\alpha_i t_i}{t-t^*}\\ &= \frac{1 - t^*}{t-t^*} := \sigma_2 \geq 1
    \end{align*}
    because $1\geq t \implies 1-t^* \geq t-t^*$.
\end{itemize}
Then, $\sigma$ is a continuous function of closed and bounded domain $\mc
S = \prod_{i=1}^n \left[0,\min\br{1,\alpha_i\frac{1-t_i}{t-t^*}}\right]$. By the intermediate value theorem, since $\sigma(0) = 0$ and $\sigma(\lambda^*) \geq \min(\sigma_1,\sigma_2) \geq 1$, there exists $\lambda \in \mc{S}$ such that $\sigma(\lambda) = 1$ since $1 \in [\sigma(0), \sigma(\lambda^*)]$. 

\subsection{Proof of Corollary \ref{corollary:mixture}}\label{subsec:corollary_mixture_proof}
We proceed by double inclusion.
\subsubsection{$\sum_{i=1}^n\alpha_i \regtradeoffindex{f}{i}  \subseteq \regtradeoffindex{f}{m}$}
Let $\beta^i = \begin{bmatrix}
    \beta_\mathrm{I}^i \\ \beta_\mathrm{II}^i
\end{bmatrix} \in \regtradeoffindex{f}{i}$, $i \in \Iintv{1,n}$. Letting $\beta_\mathrm{I}^m = \sum_{i=1}^n \alpha_i \beta_\mathrm{I}^i$, first observe that
\begin{equation*}
1-\beta_\mathrm{I}^m = 1-\br{\sum_{i=1}^n \alpha_i \beta_\mathrm{I}^i}\geq \beta_\mathrm{II}^m := \sum_{i=1}^n \alpha_i \beta_\mathrm{II}^i \geq \sum_{i=1}^n \alpha_i f_i(\beta_\mathrm{I}^i).
\end{equation*}
This is due to the definition of $\regtradeoffindex{f}{i}$, $1-\beta_\mathrm{I}^i \geq \beta_\mathrm{II}^i \geq f_i(\beta_\mathrm{I}^i)$ for $i \in \Iintv{1,n}$. 

By the previous lemma we have that
\begin{equation*}
    \beta_\mathrm{II}^m \geq \sum_{i=1}^n \alpha_i f_i(\beta_\mathrm{I}^i)\geq f_m(\beta_\mathrm{I}^m).
\end{equation*}
Indeed, $(\beta_\mathrm{I}^i)_{i=1}^n$ is a feasible solution of the minimisation defining $f_m(\beta_\mathrm{I}^m)$.\\
Writing $\beta^m = \begin{bmatrix}
    \beta_\mathrm{I}^m \\ \beta_\mathrm{II}^m
\end{bmatrix}$, by construction $\sum_{i=1}^n\alpha_i \beta^i = \beta^m$. $f_m(\beta_\mathrm{I}^m) \leq \beta_\mathrm{II}^m \leq 1-\beta_\mathrm{I}^m$ as shown above. Thus, $\beta^m = \sum_{i=1}^n\alpha_i \beta^i \in \regtradeoffindex{f}{m}.$

\subsubsection{$\regtradeoffindex{f}{m} \subseteq \sum_{i=1}^n\alpha_i \regtradeoffindex{f}{i}$}
Let $\beta^m = \begin{bmatrix}
    \beta_\mathrm{I}^m \\ \beta_\mathrm{II}^m
\end{bmatrix} \in \regtradeoffindex{f}{m}$. \begin{enumerate}[i.]
    \item If $\beta^m$ is on the lower boundary of $\regtradeoffindex{f}{m}$, i.e. $\beta_\mathrm{II}^m = f_m(\beta_\mathrm{I}^m)$, then by Lemma~\ref{lem:mixture}, since $f_m(\beta_\mathrm{I}^m) = \min \cbr{\sum_{i=1}^n \alpha_i f_i(\beta_\mathrm{I}^i) \ | \ \sum_{i=1}^n \alpha_i \beta_\mathrm{I}^i = \beta_\mathrm{I}^m, \beta_\mathrm{I}^i \in [0,1] }$, there exists $(\beta_\mathrm{I}^i)_{i=1}^n \in [0,1]^n$ such that $\sum_{i=1}^n \alpha_i \beta_\mathrm{I}^i = \beta_\mathrm{I}^m$ and $\sum_{i=1}^n \alpha_i f_i(\beta_\mathrm{I}^i) = \beta_\mathrm{I}^m = f_m(\beta_\mathrm{I}^m)$. Thus \begin{equation*}
        \begin{bmatrix}
    \beta_\mathrm{I}^m \\ f_m(\beta_\mathrm{I}^m)
\end{bmatrix} = \sum_{i=1}^n \alpha_i \underbrace{\begin{bmatrix}
    \beta_\mathrm{I}^i \\ f_i(\beta_\mathrm{I}^i)
\end{bmatrix}}_{\in \regtradeoffindex{f}{i}} \in \sum_{i=1}^n \alpha_i \regtradeoffindex{f}{i}.
    \end{equation*}
    \item If $\beta^m$ is on or above the highest of the lower boundaries of $\cbr{\regtradeoffindex{f}{i}}_{i=1}^n$, i.e. $\beta_\mathrm{II}^m \geq \max\br{f_i(\beta_\mathrm{I}^m)}_{i=1}^n$, then $\beta^m$ is in $\cap_{i=1}^n \regtradeoffindex{f}{i}$. Thus $\beta^m = \sum_{i=1}^n \alpha_i \beta^m \in \sum_{i=1}^n \alpha_i \regtradeoffindex{f}{i}.$
    \item If $\beta^m$ sits between the lower boundary of $\regtradeoffindex{f}{m}$ and the highest of the lower boundaries of $\cbr{\regtradeoffindex{f}{i}}_{i=1}^n$, i.e. $f_m(\beta_\mathrm{I}^m) \leq \beta_\mathrm{II}^m \leq \max\br{f_i(\beta_\mathrm{I}^m)}_{i=1}^n = f_{i^*}(\beta_\mathrm{I}^m)$ with $i^* \in \arg\max_{i\in\Iintv{1,n}} f_i(\beta_\mathrm{I}^m)$, observe that in this case $\beta^m$ sits on the vertical segment \begin{equation*}
        S = \cbr{\lambda\begin{bmatrix}
    \beta_\mathrm{I}^m \\ f_m(\beta_\mathrm{I}^m)
\end{bmatrix} + (1-\lambda)\begin{bmatrix}
    \beta_\mathrm{I}^m \\ f_{i^*}(\beta_\mathrm{I}^m)
\end{bmatrix} \ | \ \lambda \in [0,1]}.
    \end{equation*}
    In the two previous points we have shown that the two ends of the segment $S$ are elements of $\sum_{i=1}^n \alpha_i \regtradeoffindex{f}{i}$. $\sum_{i=1}^n \alpha_i \regtradeoffindex{f}{i}$ is a convex combination of convex sets $\regtradeoffindex{f}{i}$, thus $\sum_{i=1}^n \alpha_i \regtradeoffindex{f}{i}$ is convex itself \cite{boyd_convex_optimization}. Thus $S \subseteq \sum_{i=1}^n \alpha_i \regtradeoffindex{f}{i}$, in particular $\beta^m \in \sum_{i=1}^n \alpha_i \regtradeoffindex{f}{i}$.
\end{enumerate}
We have shown by case disjunction that $\beta^m \in \sum_{i=1}^n \alpha_i \regtradeoffindex{f}{i}$.

\subsection{Proof of Theorem \ref{thm:hetertwo}}\label{subsec:proof_heter}
\subsubsection{Defining the dominating mechanism $M$}
Let $D_0,D_1$ be neighbouring datasets, with $D$ supported on $\cbr{D_0,D_1}$. Define distributions $P_i^1$ on $\cbr{0,3}$ and $P_i^2$ on $\cbr{1,2}$: 
\begin{equation*}
     P_i^1(x) = \begin{cases}
        \frac{e^{\eps_1}}{e^{\eps_1} + 1} &\text{ if } (i = 0, x=0) \text{ or }(i=1, x= 3),\\
        \frac{1}{e^{\eps_1} + 1} &\text{ if } (i = 0, x=3) \text{ or }(i=1, x= 0),
    \end{cases}
\end{equation*}
and 
\begin{equation*}
    P_i^2(x) = \begin{cases}
        \frac{e^{\eps_2}}{e^{\eps_2} + 1} &\text{ if } (i = 0, x=1) \text{ or }(i=1, x= 2),\\
        \frac{1}{e^{\eps_2} + 1} &\text{ if } (i = 0, x=2) \text{ or }(i=1, x= 1).
    \end{cases}
\end{equation*}
For $j \in \cbr{1,2}$, let the mechanism $M^j$ output $X_0^j \sim P_0^j$ in the case of the null hypothesis i.e. $D=D_0$, $X_1^j \sim P_1^j$ else, $D = D_1$. Thus $M^j$ is $\eps_j$-DP binary randomised response. Let $M^{x,y}$ be the composition of $x$ replicas of $M^1$ concatenated with $y$ replicas of $M^2$. Then $M^{x,y}$ outputs $X_0 = ((X_0^1)^x,(X_0^2)^y) \sim \Tilde{P}_0 = (P_0^1)^x(P_0^2)^y$ in the case of the null hypothesis, and $X_1 = ((X_1^1)^x,(X_1^2)^y) \sim \Tilde{P}_1 = (P_1^1)^x(P_1^2)^y$ else, where $\Tilde{P}_0$ and $\Tilde{P}_1$ are distributions on $\Iintv{0,3}^{x+y}$.\\
It remains to compute the privacy region of $M := M^{x,y}$ and to show that it is the largest composition region in this case. 
\subsubsection{Privacy region of $M$}\label{subsubsec:privacy_reg_heter}
Let $k = x+y$. Let $s^k \in \cbr{0,1,2,3}^k$, and define
\begin{itemize}
    \item $a := a(s^k) = \abs{\cbr{i \  | \ s_i = 0}}$,
    \item $b := b(s^k) = \abs{\cbr{i \  | \ s_i = 1}}$,
    \item $c := c(s^k) = \abs{\cbr{i \  | \ s_i = 2}}$,
    \item $d := d(s^k) = \abs{\cbr{i \  | \ s_i = 3}}$.
\end{itemize}
Thus, we have that $(a,b,c,d) \in \Iintv{0,k}^4$ and $a+b+c+d = k$. Additionally, $x = a+d$, $y=b+c$.\\

For $s^k \in \cbr{0,1,2,3}^k$ such that $(s_1,\ldots,s_x) \in \cbr{0,3}^x$ and $(s_{x+1}, \ldots, s_{x+y}) \in \cbr{1,2}^y$, we compute the likelihoods $\Tilde{P}_j(s^k)$:\begin{align*}
\Tilde{P}_0(s^k) &= \br{\prod_{i=1}^x P_0^1(s_i)} \br{\prod_{i=1}^{y} P_0^2(s_{x+i})}\\
&=  \br{\frac{1}{e^{\eps_1}+1}}^{x}e^{a\eps_1}\br{\frac{1}{e^{\eps_2}+1}}^{y}e^{b\eps_2}\\
\Tilde{P}_0(s^k)&= \br{\frac{1}{e^{\eps_1}+1}}^{x}\br{\frac{1}{e^{\eps_2}+1}}^{y}e^{a\eps_1+b\eps_2},
\end{align*}
and similarly\[
\Tilde{P}_1(s^k) = \br{\frac{1}{e^{\eps_1}+1}}^{x}\br{\frac{1}{e^{\eps_2}+1}}^{y}e^{d\eps_1+c\eps_2}.
\]
Drawing inspiration from the proofs from \cite{compositiontheorem,dptv}, we are looking for all pairs $(\eps,\delta)$ such that, for the hypothesis testing problem $\calH(\Tilde{P}_0, \Tilde{P}_1)$,
\begin{align}
1-\Tilde{P}_0(A) = \beta_\mathrm{I} \geq -e^\eps \beta_\mathrm{II} + 1-\delta = -e^\eps \Tilde{P}_1(A) + 1-\delta\label{equ:hyptest_dp_base}
\end{align}
for any non-rejection set $A \subseteq \cbr{0,3}^x \times \cbr{1,2}^y$. For each $(\eps,\delta)$ found, the mechanism $M$ is $(\eps,\delta)$-DP as Equation~\eqref{equ:hyptest_dp_base} is the binary hypothesis testing characterisation of $(\eps,\delta)$-DP \cite{compositiontheorem}. Since the privacy region of $M$ is convex, it is entirely defined by all such line-offset pairs $(\eps,\delta)$ \cite{compositiontheorem}.\\
Firstly, we determine all the possible slopes $e^\eps$. By the Neyman-Pearson lemma, the optimal tests for the hypothesis testing problem $\calH(\Tilde{P}_0, \Tilde{P}_1)$, minimizing $\beta_\mathrm{II}$ for a fixed maximum value of $\beta_\mathrm{I}$, are of the form $A(\eps)  = \cbr{s^k\ | \ \frac{\Tilde{P}_0(s^k)}{\Tilde{P}_1(s^k)} \geq e^\eps} = \cbr{s^k\ | \ {\Tilde{P}_0(s^k)}-e^\eps{\Tilde{P}_1(s^k)} \geq 0}$. We are thus interested in\[
    \frac{\tilde{P}_0(s^k)}{\tilde{P}_1(s^k)} = e^{\eps_1(a-d)+\eps_2(b-c)},
\]
looking for all the values $e^\eps$ this likelihood ratio can take. With $x=a+d$ and $y=b+c$, we can write
\begin{equation*}
    \frac{\tilde{P}_0(s^k)}{\tilde{P}_1(s^k)} = e^{\eps_1(a+d-2d)+\eps_2(b+c-2c)} = e^{\eps_1(x-2a^*)+\eps_2(y-2b^*)}
\end{equation*}
where $d:=a^* \in \Iintv{0,x}, c:=b^* \in \Iintv{0,y}$.\\
By the symmetry of DP, it is sufficient to keep the slopes $\eps_{a^*,b^*}^{x,y}$ with $\eps_{a^*,b^*}^{x,y} = \eps_1(x-2a^*)+\eps_2(y-2b^*) \geq 0$.\\
Secondly, we find the matching $\delta$ for each $\eps$. Rewrite \eqref{equ:hyptest_dp_base} as \[
1-\delta \leq \beta_\mathrm{I} + e^{\eps}\beta_\mathrm{II} = 1-\tilde{P}_0(A)+e^\eps\tilde{P}_1(A).
\]
For an optimal non-rejection set $A(\eps)$, the right-hand side is minimised and the inequality becomes an equality:\begin{align*}
1-\delta &= 1-\tilde{P}_0(A(\eps))+e^\eps\tilde{P}_1(A(\eps))\\
&= \min_{A \subseteq \cbr{0,3}^x \times \cbr{1,2}^y} 1-\tilde{P}_0(A)+e^\eps\tilde{P}_1(A),
\end{align*}
or equivalently,\[
\delta = \max_{A \subseteq \cbr{0,3}^x \times \cbr{1,2}^y} \tilde{P}_0(A)-e^\eps\tilde{P}_1(A).
\]
Consequently, for each slope $\eps_{a^*,b^*}^{x,y} = \eps_1(x-2a^*)+\eps_2(y-2b^*)$ such that $(a^*,b^*) \in S(\eps_1,\eps_2;x,y) = \cbr{(a^*,b^*) \ | \ \eps_1(x-2a^*)+\eps_2(y-2b^*) \geq 0} \in \Iintv{0,x} \times \Iintv{0,y}$, we can compute the corresponding offset $\delta_{a^*,b^*}^{x,y}$.
\begin{align*}
    \delta_{a^*,b^*}^{x,y} &= \max_{A \subseteq \cbr{0,3}^x \times \cbr{1,2}^y} \Tilde{P}_0(A) - e^{\eps_{a^*,b^*}^{x,y}} \Tilde{P}_1(A)\\
    &= \sum_{s^k \in \cbr{0,3}^x \times \cbr{1,2}^y}\max\br{0, \Tilde{P}_0(s^k) - e^{\eps_{a^*,b^*}^{x,y}}\Tilde{P}_1(s^k)}
\end{align*}
Observe that $\Tilde{P}_j$ depend on $s^k$ only through $a(s^k)$ and $b(s^k)$. Thus, if $a(s^k) = a$ and $b(s^k) = b$,\[
\Tilde{P}_j(s^k) = \Tilde{P}_j(0^a3^{x-a}1^b2^{y-b}) := \Tilde{P}_j(s^{a,b}).
\]
For a given pair $(a,b) \in \Iintv{0,x} \times \Iintv{0,y}$, there exists $\binom{x}{a}\binom{y}{b}$ sequences $s^k \in \cbr{0,3}^x \times \cbr{1,2}^y$ such that $a(s^k)=a$ and $b(s^k) = b$. Then, by grouping all $s^k$ with same values $a(s^k)$ and $b(s^k)$,
\[
     \delta_{a^*,b^*}^{x,y} =\sum_{b=0}^y\sum_{a=0}^x \binom{x}{a}\binom{y}{b}\max\br{0, \Tilde{P}_0(s^{a,b}) - e^{\eps_{a^*,b^*}^{x,y}}\Tilde{P}_1(s^{a,b})}.
\]
To simplify the max, observe that
\begin{align*}
    &\Tilde{P}_0(0^a3^{x-a}1^b2^{y-b}) - e^{\eps_{a^*,b^*}^{x,y}}\Tilde{P}_1(0^a3^{x-a}1^b2^{y-b}) \geq 0 \\
    \iff &e^{a\eps_1 + b\eps_2}-e^{\eps_{a^*,b^*}^{x,y}} e^{\eps_1(x-a) + \eps_2(y-b)} \geq 0\\
    \iff &e^{a\eps_1 + b\eps_2}- e^{\eps_1(x-2a^* + x-a) + \eps_2(y-2b^*+y-b)} \geq 0\\
    \iff &e^{a\eps_1 + b\eps_2}- e^{\eps_1(2(x-a^*)-a) + \eps_2(2(y-b^*)-b)} \geq 0\\
    \iff &a\eps_1 + b\eps_2\geq \eps_1(2(x-a^*)-a) + \eps_2(2(y-b^*)-b) \\
    \iff &2a\eps_1 + 2b\eps_2 \geq 2(x-a^*)\eps_1 + 2(y-b^*)\eps_2\\
    \iff &a\eps_1 + b\eps_2 \geq (x-a^*)\eps_1 + (y-b^*)\eps_2\\
    \iff &a \geq (y-b^*-b)\frac{\eps_2}{\eps_1} + (x-a^*).
\end{align*}
Consequently,
\begin{align}
  \delta_{a^*,b^*}^{x,y} &= \sum_{b=0}^y\sum_{a=a_0(b)}^x \binom{x}{a}\binom{y}{b} \Tilde{P}_0(s^{a,b}) - e^{\eps_{a^*,b^*}^{x,y}}\Tilde{P}_1(s^{a,b})\nonumber\\
  &=  \br{\frac{1}{e^{\eps_1}+1}}^x\br{\frac{1}{e^{\eps_2}+1}}^y \sum_{b=0}^y\sum_{a=a_0(b)}^x \binom{x}{a}\binom{y}{b}\cdot \nonumber\\ &\br{e^{a\eps_1 + b\eps_2}- e^{\eps_1(2(x-a^*)-a) + \eps_2(2(y-b^*)-b)}} \label{delta_a*b*}
\end{align}
where
\begin{equation*}
    a_0(b) = \max\br{0,\lceil (y-b^*-b)\frac{\eps_2}{\eps_1} + (x-a^*) \rceil}.
\end{equation*}
This was the last step to prove the correctness of Algorithm \ref{alg:het_comp}.

\subsubsection{$M$ has the largest privacy region}\label{subsubsec:converse_proof}
We again proceed similarly as to \cite{compositiontheorem,dptv}. Each of the $x+y$ randomised responses defining $M$ only depends on its input through the hypothesis. Also, $\eps$-binary randomised response being the extremal mechanism for $\eps$-DP \brext{\cite{compositiontheorem}}, its privacy region $\reg{\eps,0}$ contains the privacy region of any $\eps$-DP mechanism by construction. Then, by Remark~\ref{rem:partial_converse}, any set of $x$ $\eps_1$-DP mechanisms and $y$ $\eps_2$-DP mechanisms are dominated by $x$ instances of $\eps_1$-binary randomised response and $y$ of $\eps_2$-binary randomised response. Lastly, by applying Lemma~\ref{lem:domination}, we conclude that the privacy region of the composition of $x$ $\eps_1$-DP mechanisms and $y$ $\eps_2$-DP mechanisms on the neighbouring pair $D_0,D_1$ is tightly bounded by $\reg{M,D_0,D_1}$. Since this works for an arbitrary neighbouring pair $D_0,D_1$, then the privacy region of the composition of $x$ $\eps_1$-DP mechanisms and $y$ $\eps_2$-DP mechanisms is tightly bounded by $\reg{M}$.

\subsection{Proof of Lemma \ref{lemma:heter_approx_dp_comp}} \label{subsec:proof_heter_approx}

For $i \in \Iintv{1,k}$, we define the distributions $P_0^i$ and $P_1^i$ on $\cbr{0,1,2,3}$:
\begin{equation*}
     P_0^i(x) = 
     \begin{cases}
        \delta_i & x=0,\\
        (1-\delta_i) \frac{e^{\eps_i}}{e^{\eps_i} + 1} & x=1,\\
        (1-\delta_i) \frac{1}{e^{\eps_i} + 1} & x=2,\\
        0 & x=3,
    \end{cases}
\end{equation*}
and
\begin{equation*}
     P_1^i(x) = 
     \begin{cases}
        0 &\text{ if } x=0,\\
        (1-\delta_i) \frac{1}{e^{\eps_i} + 1} &\text{ if } x=1,\\
        (1-\delta_i) \frac{e^{\eps_i}}{e^{\eps_i} + 1} &\text{ if } x=2,\\
        \delta_i &\text{ if } x=3.
    \end{cases}
\end{equation*}

For $i \in \Iintv{1,k}$, let the mechanism $M_i$ output $X_0^i \sim P_0^i$ in the case of the null hypothesis, $X_1^i \sim P_1^i$ otherwise. Let $M$ be the composition of $M_1, \ldots, M_k$. Since $\reg{M_i} = \regdp{\eps_i}{\delta_i}$, $M_i$'s are dominating mechanisms. From Lemma~\ref{lem:domination}, we conclude that $\reg{M}$ has the largest region, i.e., $\regheterdpgen{\boldeps,\bolddelta} = \reg{M}$.

We let $s^k \in \{0,1,2,3\}^k$ be an output of $M$, where each $s_i, i \in \Iintv{1,k}$ is independent of the rest. As, for each $i \in \Iintv{1,k}$, $s_i \in \{0,3\}$ with probability $\delta_i$, we have $s^k \in \{1,2\}^k$ with probability $\prod_{i \in \Iintv{1,k}}(1-\delta_i)$. In this case, $M$ behaves as the heterogeneous composition of pure $\eps_i$-DP mechanisms, whose privacy region is $\regheterdpgen{\boldeps, \boldsymbol{0}}$. Otherwise, the input is known with certainty and the privacy region is $\regdp{0}{1}$. From Lemma~\ref{lem:mixture}, we conclude that the privacy region of $M$ is
\begin{equation}
\regheterdpgen{\boldeps,\bolddelta} = \tilde{\delta} \regdp{0}{1} + (1-\tilde{\delta}) \regheterdpgen{\boldeps, \boldsymbol{0}}
\end{equation}
where\begin{equation}
\tilde{\delta} = 1-\prod_{i \in \Iintv{1,k}}(1-\delta_i).
\end{equation}

\subsection{Proof of Theorem \ref{thm:main_gen}} \label{subsec:proof_multidp}

If $\delta_1 = 1$, then $n=1$ and the composed privacy region is $\regdp{0}{1}$. Thus, we focus on the cases where $\delta_1 < 1$ and $1-\delta_1 >0$. We first note that
\begin{equation*}
    \sum_{i = 1}^{n} \alpha_i = \sum_{i = 1}^{n} (\sigma_i - \sigma_{i+1}) = \sigma_1 - \sigma_{n+1} = 1.
\end{equation*}
Fix $t_1 = 0 $ and $t_{n+1} = \frac{1-\delta_n}{1+e^{\eps_{n}}} $. Then, for $i \in \Iintv{2, n}$, let a breakpoint $t_i$ be the smallest input value where the consecutive trade off functions $f_{\eps_{i-1},\delta_{i-1}}(t)$ and $f_{\eps_i,\delta_i}(t)$ intersect. We calculate
\begin{equation*}
    t_i = \frac{\delta_{i}-\delta_{i-1}}{e^{\eps_{i-1}}-e^{\eps_{i}}}.
\end{equation*}
Assumption~\ref{assumption:main_thm} implies that $t_1 < t_2 < \cdots < t_{n+1}$. Then, we can express $\alpha_i$ as
\begin{equation*}
    \alpha_i = \frac{(1+e^{\eps_{i}})(t_{i+1} - t_{i})}{1-\delta_1},
\end{equation*}
for $i \in \Iintv{1,n}$. Thus, $\alpha_i > 0$, as $t_{i+1} - t_{i} > 0$.

These allow us to define a pair of distributions on $\cbr{0,1,2, \dots, n} \times \cbr{0,1}$ as follows:
\begin{equation}
    P_0(x) = \begin{cases}
        \delta_1 &\quad x=(0,0), \\
        (1-\delta_1) \alpha_i \frac{e^{\eps_i}}{e^{\eps_i} + 1} &\quad x=(i,0), i \in \Iintv{1,n}, \\
        (1-\delta_1) \alpha_i \frac{1}{e^{\eps_i} + 1} &\quad x=(i,1), i \in \Iintv{1,n}, \\
        0 &\quad x=(0,1),
    \end{cases}
\end{equation}
and
\begin{equation}
    P_1(x) = \begin{cases}
        0 &\quad x=(0,0), \\
        (1-\delta_1) \alpha_i \frac{1}{e^{\eps_i} + 1} &\quad x=(i,0),  i \in \Iintv{1,n}, \\
        (1-\delta_1) \alpha_i \frac{e^{\eps_i}}{e^{\eps_i} + 1} &\quad x=(i,1), i \in \Iintv{1,n}, \\
        \delta_1 &\quad x=(0,1).
    \end{cases}
\end{equation}

These probability distributions can be expressed as a mixture of $n+1$ different distributions:
\begin{equation}
    P_\nu(x) = 
    \begin{cases}
        \delta_1P_\nu^0(x) &\text{ if } x \in \cbr{(0,0),(0,1)}, \\
        (1-\delta_1)\alpha_i P_\nu^i(x) &\text{ if } x \in \cbr{(i,0),(i,1)}, i \in \Iintv{1,n},
    \end{cases}
\end{equation}
where
\begin{equation}
    P_\nu^0(x) = 
    \begin{cases}
        0 &\text{ if } (x, \nu) \in \cbr{(0,0,1),(0,1,0)}, \\
        1 &\text{ if } (x, \nu) \in \cbr{(0,0,0),(0,1,1)},
    \end{cases}
\end{equation}
and for $i \in \Iintv{1,n}$,
\begin{equation}
    P_\nu^i(x) = 
    \begin{cases}
        \frac{e^{\eps_i}}{e^{\eps_i} + 1} &\text{ if } (x, \nu) \in \cbr{(i,0,0),(i,1,1)}, \\
        \frac{1}{e^{\eps_i} + 1} &\text{ if } (x, \nu) \in \cbr{(i,0,1),(i,1,0)}.
    \end{cases}
\end{equation}

For $i \in \Iintv{0,n}$, let the mechanism $M_i$ output $X_0^i \sim P_0^i$ in the case of the null hypothesis, $X_1^i \sim P_1^i$ otherwise. Let $M$ be a mixture of $M_0, M_1, \ldots, M_n$, such that $X_0 \sim P_0$ in the case of the null hypothesis, $X_1 \sim P_1$ otherwise. To find the privacy region of $M$, we note that $P_0(i,0)=e^{\eps_i}(t_{i+1}-t_i)$ and $P_0(i,1)=t_{i+1}-t_i$, whereas $P_1(i,0)=t_{i+1}-t_i$ and $P_1(i,1)=e^{\eps_i}(t_{i+1}-t_i)$. Hence, via the Neyman-Pearson lemma, $\reg{M} = \regdp{\boldeps}{\bolddelta}$. We would like to note that a similar observation has been made previously~\brext{\cite{compfdp}}. This observation allows us to argue that $M$ dominates all mechanisms that satisfy the same privacy guarantees simultaneously. We let $M^k$ denote the $k$-fold self-composition of $M$. Thus, from Lemma~\ref{lem:domination}, we see that $\reg{M^k}$ attains the largest region, i.e., $\regcomposedp{\boldeps}{\bolddelta}{k} = \reg{M^k}$.

To calculate the exact privacy region of $M^k$, we make use of its expression as a mixture of mechanisms, together with Lemma~\ref{lem:mixture}. If the mechanism $M_0$ is chosen at least once from the mixture, then the true hypothesis is revealed. This happens with probability $\tilde{\delta} = 1 - (1 - \delta_1)^k$. Otherwise, for each occurrence of $M$, we choose a mechanism $M_i$ with probability $\alpha_i$. 

For a given realisation, the number of times each mixture mechanism $M_i$ occurs in $M^k$ is sufficient to determine which $k$-fold heterogenous mixture is chosen. Hence, we let $\boldsymbol{j} \in \Iintv{0,k}^n $ be a counting vector such that $ \sum_{i \in \Iintv{1,n}} j_i = k $. For a given vector $\boldsymbol{j}$, the chosen mixture can be ordered in $ \binom{k}{j_1,\ldots,j_n} $ different ways and the order does not change the hypothesis test. Any such mixture occurs with probability $ \prod_{i \in \Iintv{1,n}}\alpha_i^{j_i} $ (given $M_0$ was not chosen). Thus, the privacy region of $M^k$ is a mixture of $\regdp{0}{1}$ with weight $\tilde{\delta}$ and each $\regheterdpsingleparam{\boldeps,\boldsymbol{0}}{\boldsymbol{j}}$ with weight $(1 - \tilde{\delta}) \binom{k}{j_1,\ldots,j_n} \prod_{i \in \Iintv{1,n}}\alpha_i^{j_i}$.

\subsection{$f$-DP approximation, proofs}\label{subsec:proofs_fdp_approx}
Recall that, since $f$ is convex, then its subdifferential $\partial f(x_0)$ at each point $x_0 \in [0,1]$ is non-empty.

\begin{definition}[Subdifferential]
The subdifferential of $f$ at $t_0$ is \begin{equation}
    \partial f(t_0) = \cbr{p \in \R \ | \ f(t) \geq f(t_0) + p (t-t_0), \forall x \in \mathrm{dom}(f) }. 
\end{equation}
\end{definition}
  
Indeed, the subdifferential of a convex function is never empty. If $f$ is differentiable at $x_0$, then $\partial f(x_0)= \cbr{f'(x_0)}$.

\subsubsection{$L_1$ approximation from below}\label{subsubsec:l1_below}
First, we set $\norm{\cdot} = \norm{\cdot}_1$. We seek
\begin{align}\label{equ:l1_below_max_int}
\arg\min_{\substack{(\boldeps, \bolddelta) \in (\bbR^+)^n \times [0,1]^n\\ 0 \leq  f_{\boldeps, \bolddelta} \leq f} } \norm{f-f_{\boldeps, \bolddelta}}_1 &= \arg\max_{\substack{(\boldeps, \bolddelta) \in (\bbR^+)^n \times [0,1]^n\\ 0\leq f_{\boldeps, \bolddelta} \leq f} } \int_0^1  f_{\boldeps, \bolddelta}(t) \di t.
\end{align}
It is easy to see that the optimal $n$-DP piecewise-linear approximation of $f$ is tangent to $f$ at multiple points. In fact, it is tangent to $f$ at least at $n$ points, chosen optimally in the upper half of the graph of $f$, before $c$, the unique fixed point of $f$. Thus, we parametrise the candidate $n$-DP trade-off function $k_P := k$ through its tangency points on the upper half of $f$'s curve, $P = (0 \leq t_1 \leq t_2 \leq \cdots \leq t_{n} \leq c)$. For $i \in \Iintv{1,n}$, denote by $k_i(t) = p_i t + d_i$ the $i^\text{th}$ affine piece of $k$, where $p_i \in \partial f(t_i)$ and $d_i = f(t_i) - p_it_i$. $k_i$ is maximal among $k_j$'s over exactly the interval $[x_{i-1}, x_i]$ (setting $x_0 = 0$), such that $x_i$ is the knot between $k_i$ and $k_{i+1}$: \begin{equation}\label{equ:def_x_i}
k_i(x_i) = k_{i+1}(x_i) \iff x_i = -\frac{d_{i+1} - d_{i}}{p_{i+1} - p_{i}} \ \text{ for } i \in \Iintv{1,n-1},
\end{equation}
and, at the fixed point of $k$, $x_n$, \begin{equation}\label{equ:def_x_n}
x_n = k_n(x_n) \iff x_n = \frac{d_{n}}{1-p_{n}}.
\end{equation}
Otherwise said, the set $\cbr{0 = x_0 \leq x_1 \leq \cdots \leq x_n}$ are the candidate kinks of $k$.

As $f_{\boldeps^-, \bolddelta^-}$ has maximal integral over $[0,1]$ according to Equation~\eqref{equ:l1_below_max_int}, we thus look for $P$ which maximises\begin{equation}\label{equ:sp_division}
S(P) = \int_0^1 k(t) \di t = \int_0^{x_n} k(t) \di t + \int_{x_n}^{d_1} k^{-1}(t) \di t.
\end{equation}  
Indeed, $k(0) = d_1$ i.e. $k$ intersects the $y$-axis at $(0,d_1)$, thus by symmetry it must intersect the $x$-axis at $(d_1,0)$. Then, by changing variables $u = k^{-1}(t) \iff t = k(u)$ \& $\di t = k'(u) \di u$, and integrating by parts,
\begin{equation}
\int_{x_n}^{d_1} k^{-1}(t) \di t = \int_{x_n}^0 u k'(u) \di u = \underbrace{\sbr{u k(u)}_{x_n}^0}_{=x_n^2} - \int_{x_n}^0 k(u) \di u.
\end{equation}
Inserting this back into Equation~\eqref{equ:sp_division}, we get\begin{align}
S(P) &= 2 \int_0^{x_n} k(t) \di t - x_n^2\\
&= 2 \br{\sbr{t k(t)}_{0}^{x_n} - \int_{0}^{x_n} t k'(t) \di t} - x_n^2\\
&= 2 \br{x_n^2 - \sum_{i=1}^n \int_{x_{i-1}}^{x_i} p_i t \di t} - x_n^2 \\ 
&= x_n^2 - \sum_{i=1}^n p_i(x_i^2 - x_{i-1}^2).
\end{align}
Rearranging terms, we obtain\begin{equation}
S(P) = x_n^2 (1-p_n) + \sum_{i=1}^{n-1} x_i^2 (p_{i+1}-p_i).
\end{equation}
We can simplify $S(P)$ further using Equations~\eqref{equ:def_x_i} and~\eqref{equ:def_x_n}, observing $x_i^2 (p_{i+1}-p_i) = x_i (d_i - d_{i+1})$, $x_n^2 (1-p_n) = x_n d_n$, and thus \begin{equation}
S(P) = x_n d_n+ \sum_{i=1}^{n-1} x_i (d_i - d_{i+1}) = x_1 d_1 + \sum_{i=2}^n d_i(x_i-x_{i-1}).
\end{equation} 
We summarise these findings in the following theorem.
\begin{theorem}[$f$-DP $L_1$ approximation by an $n$-DP trade-off function from below]
Let $f:[0,1] \to [0,1]$ be a trade-off function with unique fixed point $c$. Then the optimal $L_1$ approximation of $f$ from below by an $n$-DP trade-off function $f_{\boldeps^-, \bolddelta^-}$ is given through its tangency points $P^* = (0 \leq t_1 \leq t_2 \leq \cdots \leq t_{n} \leq c)$ such that, when $t \in [x_{i-1}, x_{i}]$, $f_{\boldeps^-, \bolddelta^-}(t) = p_i t + d_i$ with $p_i \in \partial f(t_i)$, $d_i = f(t_i) - p_it_i$ and $x_i = -\frac{d_{i+1} - d_{i}}{p_{i+1} - p_{i}}$, setting $x_0 = 0$ and $x_n = \frac{d_{n}}{1-p_{n}}$. $P^*$ solves\begin{equation}
P^* \in \arg \max_{P = (0 \leq t_1 \leq t_2 \leq \cdots \leq t_{n} \leq c)} x_n d_n+ \sum_{i=1}^{n-1} x_i (d_i - d_{i+1}) = x_1 d_1 + \sum_{i=2}^n d_i(x_i-x_{i-1}).
\end{equation}
\end{theorem}

\subsubsection{$L_1$ approximation from above}\label{sec:l1approxabove}
We seek
\begin{align}
\arg\min_{\substack{(\boldeps, \bolddelta) \in (\bbR^+)^n \times [0,1]^n\\   f_{\boldeps, \bolddelta} \geq f} } \norm{f_{\boldeps, \bolddelta} - f}_1 &= \arg\min_{\substack{(\boldeps, \bolddelta) \in (\bbR^+)^n \times [0,1]^n\\ f_{\boldeps, \bolddelta} \geq f} } \int_0^1  f_{\boldeps, \bolddelta}(t) \di t.
\end{align}
Given a partition $P = (0 = t_0 \leq t_1 \leq \cdots \leq t_n = c)$, we can easily see that the best piecewise affine approximation of $f$ from above is the chord interpolating between each consecutive pair of points $(t_i, f(t_i))$ and $(t_{i+1},f(t_{i+1}))$, i.e. \begin{equation}
    h_P(t) := h(t) = f(t_i) + \frac{f(t_{i+1})-f(t_{i})}{t_{i+1} - t_{i}}(t-t_i) := h_i(t) \text{ for }t \in [t_i, t_{i+1}].
\end{equation}
Indeed, $f$ being convex, it sits below its chords, hence $h \geq f$, and the interpolating piecewise affine function is optimal for a given partition $P$ since a non-interpolating one can be trivially improved by bringing down the $y$-value of a knot that would not be sitting on $f$'s graph. In particular, $h(0) = f(0)$ and $h(c) = f(c)=c$.

The aim is thus to minimise the area under the curve of $h$, which is a function of $P$. First observe that it is sufficient to minimise the integral of $h$ over $[0,c]$ instead of $[0,1]$, by symmetry of $h$ with respect to $y=x$ and $h(c) = c$. Second, recall the midpoint rule for affine functions, which we will prove here for completeness: each $h_i(t) = a_i t + b_i$ is affine over $[t_i,t_{i+1}]$, and thus\begin{align}
\int_{t_{i}}^{t_{i+1}} h_i(t) \di t &= \int_{t_{i}}^{t_{i+1}} a_i t + b_i \di t \\
&= \sbr{\frac{a_i}{2}t^2 + b_i t}_{t_{i}}^{t_{i+1}}\\
&= \frac{a_i}{2}(t_{i+1}^2 - t_i^2) + b_i(t_{i+1}-t_i)\\
&= a_i (t_{i+1}-t_i) \frac{t_{i+1}+t_i}{2} + b_i (t_{i+1}-t_i)\\
&= (t_{i+1} - t_i) \br{a_i \frac{t_{i+1}+t_i}{2} + b_i}\\
&= (t_{i+1} - t_i) h_i\br{ \frac{t_{i+1}+t_i}{2}}.
\end{align}
Then, observe that $h_i$ is the chord connecting $(t_i,f(t_i))$ to $(t_{i+1}, f(t_{i+1}))$, thus\begin{equation}
    h_i\br{ \frac{t_{i+1}+t_i}{2}} = \frac{f(t_i)+f(t_{i+1})}{2}.
\end{equation} 
We conclude that\begin{align}
    \int_0^c h(t) \di t &= \sum_{i=0}^{n-1} \int_{t_i}^{t_{i+1}} h_i(t) \di t\\ 
    &=\sum_{i=0}^{n-1} (t_{i+1}-t_i)\frac{f(t_i)+f(t_{i+1})}{2}.
\end{align}
The previous observations are combined in the following theorem.
\begin{theorem}[$f$-DP $L_1$ approximation by an $n$-DP trade-off function from above]
Let $f:[0,1] \to [0,1]$ be a trade-off function with unique fixed point $c$. Then the optimal $L_1$ approximation of $f$ from above by an $n$-DP trade-off function is given through $P^* = (0 \leq t_0 \leq \cdots \leq t_n = c)$ with \begin{equation}
    f_{\boldeps^+, \bolddelta^+}(t) = \max_{i=0}^{n-1} f(t_i) + \frac{f(t_{i+1})-f(t_{i})}{t_{i+1} - t_{i}}(t-t_i) \text{ for } t \in [0,c]
\end{equation}
such that $P^*$ solves\begin{equation}
    P^* \in \arg\min_{P := (0 = t_0 \leq t_1 \leq \cdots \leq t_n = c)} \sum_{i=0}^{n-1} (t_{i+1}-t_i)\frac{f(t_i)+f(t_{i+1})}{2}.
\end{equation}
\end{theorem}

\subsubsection{$L_\infty$ approximation from below}
In this section, we set $\norm{\cdot} = \norm{\cdot}_\infty$ and we seek\begin{equation}
f_{\boldeps^-, \bolddelta^-} \in \arg\min_{\substack{(\boldeps, \bolddelta) \in (\bbR^+)^n \times [0,1]^n\\ 0 \leq  f_{\boldeps, \bolddelta} \leq f} } \norm{f-f_{\boldeps, \bolddelta}}_\infty = \arg\min_{\substack{(\boldeps, \bolddelta) \in (\bbR^+)^n \times [0,1]^n\\ 0 \leq  f_{\boldeps, \bolddelta} \leq f} } \max_{t \in [0,1]} f(t)-f_{\boldeps, \bolddelta}(t).
\end{equation}
We reuse the notation of~\ref{subsubsec:l1_below}. By convexity of $f$, the maximal error $f(t)-f_{\boldeps^-, \bolddelta^-}(t)$ occurs at precisely the kinks $\cbr{x_i}_{i=1}^{n}$ or at the initial point $x_0 = 0$, hence the following result. 

\begin{theorem}[$f$-DP $L_\infty$ approximation by an $n$-DP trade-off function from below]
Let $f:[0,1] \to [0,1]$ be a trade-off function with unique fixed point $c$. Then the optimal $L_\infty$ approximation of $f$ from below by an $n$-DP trade-off function $f_{\boldeps^-, \bolddelta^-}$ is given through its tangency points $P^* = (0 \leq t_1 \leq t_2 \leq \cdots \leq t_{n} \leq c)$ such that, when $t \in [x_{i-1}, x_{i}]$, $f_{\boldeps^-, \bolddelta^-}(t) = p_i t + d_i$ with $p_i \in \partial f(t_i)$, $d_i = f(t_i) - p_it_i$ and $x_i = -\frac{d_{i+1} - d_{i}}{p_{i+1} - p_{i}}$, setting $x_0 = p_0= 0$, $d_0 = d_1$ and $x_n = \frac{d_{n}}{1-p_{n}}$. $P^*$ solves\begin{equation}
P^* \in \arg \min_{P = (0 \leq t_1 \leq t_2 \leq \cdots \leq t_{n} \leq c)} \max_{i=0}^n f(x_i) - (p_i x_i + d_i).
\end{equation}
\end{theorem}

\subsubsection{$L_\infty$ approximation from above}
The goal is to compute
\begin{align}
\arg\min_{\substack{(\boldeps, \bolddelta) \in (\bbR^+)^n \times [0,1]^n\\   f_{\boldeps, \bolddelta} \geq f} } \norm{f_{\boldeps, \bolddelta} - f}_\infty &= \arg\min_{\substack{(\boldeps, \bolddelta) \in (\bbR^+)^n \times [0,1]^n\\ f_{\boldeps, \bolddelta} \geq f} } \max_{t\in[0,1]} f_{\boldeps, \bolddelta}(t) - f(t).
\end{align}
By the same arguments as in Section~\ref{sec:l1approxabove}, the optimal $f_{\boldeps^+, \bolddelta^+}$ will be constructed through chords sitting above $f$'s curve, intersecting it at optimally chosen points $P = (0 = t_0 \leq t_1 \leq \cdots \leq t_n = c)$. 

\begin{theorem}[$f$-DP $L_\infty$ approximation by an $n$-DP trade-off function from above]
Let $f:[0,1] \to [0,1]$ be a trade-off function with unique fixed point $c$. Then the optimal $L_\infty$ approximation of $f$ from above by an $n$-DP trade-off function is given through $P^* = (0 = t_0 \leq t_1 \leq \cdots \leq t_n = c)$ with \begin{equation}
    f_{\boldeps^+, \bolddelta^+}(t) = \max_{i=0}^{n-1} f(t_i) + \frac{f(t_{i+1})-f(t_{i})}{t_{i+1} - t_{i}}(t-t_i) \text{ for } t \in [0,c],
\end{equation}
such that $P^*$ solves\begin{equation}\label{equ:thmlinfapproxabove}
    P^* \in \arg\min_{P := (0 = t_0 \leq t_1 \leq \cdots \leq t_n = c)} \max_{i=0}^{n-1} \max_{t \in [t_{i}, t_{i+1}]} \br{f(t_i) + \frac{f(t_{i+1})-f(t_{i})}{t_{i+1} - t_{i}}(t-t_i)- f(t)}.
\end{equation}
\end{theorem}
Note that the objective of the innermost maximisation problem in Equation~\eqref{equ:thmlinfapproxabove} is concave.

\subsection{Computation of the mixture of piecewise affine functions}\label{subsec:computation_piecewise_affine}
Lemma \ref{lem:mixture} states that, given trade-off functions $\cbr{f_i}_{i=1}^n$ with associated weights $\cbr{\alpha_i}_{i=1}^n \subseteq (0,1]$ such that $\sum_{i=1}\alpha_i=1$, the trade-off function of the mixture of the corresponding $n$ hypothesis tests is
\begin{equation}\label{equ:mixture_func}
    f_m(t) = \min_{\substack{t_i \in [0,1], \ i \in \Iintv{1,n}\\ \sum_{i=1}^n \alpha_i t_i = t}} \sum_{i=1}^n \alpha_i f_i(t_i).
\end{equation}
The computation of such a function is non-trivial. Equation~\eqref{equ:mixture_func} looks very similar to an infimal convolution. 
\begin{definition}[Infimal convolution]\label{def:infconv} 
Let $g_i: \R \to \R \cup\cbr{\pm\infty}$ be functions, for $i=1$ to $n$. Their infimal convolution $g: \R \to \R \cup\cbr{\pm\infty}$ is defined by
\begin{equation*}
    g(t) = \br{\square_{i=1}^n g_i}(t) = \inf_{\br{x_i}_{i=1}^n: \sum_{i=1}^n x_i = t} \sum_{i=1}^n g_i(x_i).
\end{equation*}
\end{definition}
$f_m$ can be written as an infimal convolution of some functions. Extend $f_i$ by letting $f_i(t) = +\infty$ when $t \not \in [0,1]$. Define
\begin{equation*}
    g_i(x) = \alpha_i f_i\br{\frac{x}{\alpha_i}},
\end{equation*}
where $g_i(x) = +\infty \iff x \not\in [0,\alpha_i]$. Effectively, this is a change of variables $x_i = t_i \alpha_i$. We can write
\begin{align*}
    f_m(t) &= \min_{\substack{t_i \in [0,1], \ i \in \Iintv{1,n}\\ \sum_{i=1}^n \alpha_i t_i = t}} \sum_{i=1}^n \alpha_i f_i(t_i)\\
    &= \min_{\substack{t_i \in [0,1], \ i \in \Iintv{1,n}\\ \sum_{i=1}^n \alpha_i t_i = t}} \sum_{i=1}^n g_i(\alpha_it_i)\\
    &=\min_{\substack{\alpha_i t_i \in [0,\alpha_i], \ i \in \Iintv{1,n}\\ \sum_{i=1}^n \alpha_i t_i = t}} \sum_{i=1}^n g_i(\alpha_it_i)\\
    &= \min_{\substack{x_i \in [0,\alpha_i], \ i \in \Iintv{1,n}\\ \sum_{i=1}^n x_i = t}} \sum_{i=1}^n g_i(x_i)\\
    &= \min_{\substack{x_i \in \R, \ i \in \Iintv{1,n}\\ \sum_{i=1}^n x_i = t}} \sum_{i=1}^n g_i(x_i)\\
    f_m(t) &= \br{\square_{i=1}^n g_i}(t).
\end{align*}
The second to last step is due to $g_i(x) = +\infty$ for $x \notin [0,\alpha_i]$.

An infimal convolution can be computed through the \textbf{convex conjugate} \cite{boyd_convex_optimization}.
\begin{definition}[Convex conjugate]
Let $f: \R \to \R\cup \cbr{\pm\infty}$ be a function. Its convex conjugate or Legendre-Fenchel conjugate $f^*:\R \to \R\cup \cbr{\pm\infty}$ is defined by
\begin{equation*}
    f^*(s) = \sup_{t\in\R} st - f(t).
\end{equation*}
\end{definition}
Known convex conjugate properties \cite{boyd_convex_optimization} include the sequel.
\begin{proposition}[Convex conjugate of an infimal convolution]
A few properties of the convex conjugate will be important to us. They are based on the fact that a proper function $f = f^{**}$ if and only if $f$ is convex and lower semi-continuous.\\
Let $g_i$ be proper, convex and lower semicontinuous. Then
\begin{enumerate}
    \item the convex conjugate of the infimal convolution of $g_i$ is the sum of their convex conjugates:
    \begin{equation*}
        \br{\square_{i=1}^n g_i}^* = \sum_{i=1}^n g_i^*.
    \end{equation*} 
    \item the convex conjugate of their summation is the infimal convolution of their convex conjugates: \begin{equation*}
        \br{\sum_{i=1}^n g_i}^* = \square_{i=1}^n g_i^*.
    \end{equation*}
\end{enumerate}
Lastly, observe that the infimal convolution of proper, convex and lower semicontinuous functions is convex and lower semicontinuous.
\end{proposition}
Coupling these statements, we obtain the following lemma.
\begin{lemma}
\begin{equation*}
    f_m = f_m^{**} = \br{\sum_{i=1}^n g_i^*}^* = \br{\sum_{i=1}^n \alpha_i f_i^*}^*.
\end{equation*}
\end{lemma}
\begin{proof}
To prove this, it remains to see that $g_i^* = \alpha_i f_i^*$:
\begin{align*}
    g_i^*(s) &= \sup_{t\in \R} st - g_i(t)\\
    &= \sup_{t\in \R} st - \alpha_i f_i\br{\frac{t}{\alpha_i}}\\
    &= \sup_{t\in \R} s\alpha_i\frac{t}{\alpha_i} - \alpha_i f_i\br{\frac{t}{\alpha_i}}\\
    &= \alpha_i\sup_{\frac{t}{\alpha_i}\in \R} s\frac{t}{\alpha_i} -  f_i\br{\frac{t}{\alpha_i}}\\
    &= \alpha_i\sup_{u\in \R} su -  f_i\br{u}\\
    g_i^*(s)&= \alpha_i f_i^*(s).
\end{align*}
\end{proof}
The formula above is only interesting if $f_i^*$ and the conjugate of their convex combinations can be computed. A particularly important case arises when $f_i$ is piecewise affine, which is the case when $f_i$ is the trade-off function of an intersection of $(\eps,\delta)$-DP constraints.

Let $f_i(t) = \max\cbr{a_{ij}t + b_{ij}}_{j=1}^{m_i}$ for $t \in [0,1]$, and $f_i(t) = +\infty$ else. We can compute $f_i^*$ through the following lemma.
\begin{proposition}[Convex conjugate of a piecewise affine function with bounded domain]\label{prop:conj_bounded}
Let $f(t) = \max\cbr{a_{j}t + b_{j}}_{j=1}^{m}$ for $t \in [t_1, t_m]$ and $+\infty$ else, such that each line constraint $(a_j,b_j)$ is active at least at one $t$, and $a_j < a_{j+1}$ for $j \in [1,m-1]$. Then, $\forall s \in \R$,
\begin{equation*}
f^*(s) = \max \cbr{t_j s - f(t_j)}_{i=1}^m
\end{equation*}
where $t_j = -\frac{b_{j+1}-b_j}{a_{j+1}-a_j} $ for $j \in [1,m-1]$.
\end{proposition}

The computation follows from \cite{boyd_convex_optimization}. Observe that $f_i^*$ is thus again a piecewise affine function, defined over the unbounded domain $\R$. $\sum_{i=1}^n \alpha_i f_i^*$ is thus itself a piecewise affine proper function defined over $\R$. The next proposition tells us how to compute its convex conjugate, which is similar - also a result from \cite{boyd_convex_optimization}.
\begin{proposition}[Convex conjugate of a piecewise affine function with unbounded domain]\label{prop:conj_unbounded}
Let $f(t) = \max\cbr{a_{j}t + b_{j}}_{j=1}^{m}$ for $t \in \R$, such that each line constraint $(a_j,b_j)$ is active at least at one $t$, and $a_j < a_{j+1}$ for $j \in [1,m-1]$. Then, $\forall s \in [a_1,a_m]$,
\begin{equation*}
f^*(s) = \max \cbr{t_j s - f(t_j)}_{i=1}^m 
\end{equation*}
where $t_j = -\frac{b_{j+1}-b_j}{a_{j+1}-a_j} $ for $j \in [1,m-1]$, and $f^*(s) = +\infty$ for $s \not\in [a_1,a_m]$.
\end{proposition}
These two propositions suggest the following algorithm to compute $f_m = \br{\sum_{i=1}^n \alpha_i f_i^*}^*$:
\begin{itemize}
    \item Compute $f_i^*$ using Proposition \ref{prop:conj_bounded}.
    \item Find the slopes and offsets of the piecewise affine function $f_m^* = \sum_{i=1}^n \alpha_i f_i^*$.
    \item Finally, conjugate back $f_m^*$ to find $f_m = f_m^{**}$ using Proposition \ref{prop:conj_unbounded}.
\end{itemize}

\bibliographystyle{unsrtnat}
\bibliography{reference}

\end{document}